\documentclass[a4paper,fleqn,numbers]{cas-sc}
\usepackage{textgreek}

\usepackage[numbers,sort&compress]{natbib}
\usepackage{subcaption}
\usepackage{siunitx}

\DeclareSIUnit{\barunit}{bar}
\newcolumntype{P}[1]{>{\raggedright\arraybackslash}p{#1}}
\newcolumntype{X}[1]{>{\centering\arraybackslash}p{#1}}

\begin{document}
\let\WriteBookmarks\relax
\def\floatpagepagefraction{1}
\def\textpagefraction{.001}

\shorttitle{}

\shortauthors{}


\title [mode = title]{Advanced analysis of beam-offset frequency-domain thermoreflectance with a line-shaped heater: A contactless tool for studying directional thermal transport}

%

\author[1]{Simon Freund}
\cormark[1]
\ead{Simon.Freund@uni-bayreuth.de}
\credit{conceptualization, investigation, methodology, writing original draft, visualization}

\affiliation[1]{organization={Department of Chemistry, University of Bayreuth},
            addressline={Universitätsstraße 30},
            city={Bayreuth},
            citysep={}, 
            postcode={95447},
            country={Germany}}

\author[2]{Pubali Chaudhury}
\ead{pchaudhury@icmab.es}
\credit{investigation, experiments, writing review/editing}

\affiliation[2]{organization={Institut de Ciència de Materials de Barcelona (ICMAB-CSIC)},
            addressline={Carrer dels Til.lers},
            city={Cerdanyola del Vallès},
            citysep={}, 
            postcode={08193},
            country={Spain}}

\author[2]{Mariano Campoy Quiles}
\ead{mcampoy@icmab.es}
\credit{writing review/editing}

\affiliation[3]{organization={Bavarian Polymer Institute (BPI)},
            addressline={Universitätsstraße 30},
            city={Bayreuth},
            citysep={}, 
            postcode={95447},
            country={Germany}}
\affiliation[4]{organization={Bayreuth Center for Colloids and Interfaces (BZKG)},
            addressline={Universitätsstraße 30},
            city={Bayreuth},
            citysep={}, 
            postcode={95447},
            country={Germany}}
\affiliation[5]{organization={Bayreuth Institute for Macromolecular Research (BIMF)},
            addressline={Universitätsstraße 30},
            city={Bayreuth},
            citysep={}, 
            postcode={95447},
            country={Germany}}
\affiliation[6]{organization={Bavarian Center for Battery Technology (BayBatt)},
            addressline={Weiherstraße 26},
            city={Bayreuth},
            citysep={}, 
            postcode={95448},
            country={Germany}}

\author[1,3,4,5,6]{Markus Retsch}
\ead{Markus.Retsch@uni-bayreuth.de}
\credit{conceptualization, resources, funding, writing review/editing, supervision}

\author[2]{Juan Sebastián Reparaz}
\cormark[1]
\ead{jsreparaz@icmab.es}
\credit{conceptualization, resources, investigation, methodology, writing review/editing}

\cortext[1]{Corresponding author}

\begin{abstract}
Heat transport in low-symmetry crystals, layered materials, and nanostructures is inherently direction-dependent. Quantifying the in-plane and cross-plane components of the thermal conductivity tensor requires measurements that isolate heat flow along a well-defined direction, ideally without contacting the sample. Frequency-domain thermoreflectance (FDTR) with a line-shaped optical heater confines the heat flow perpendicular to the line, and its beam-offset variant (BO-FDTR), which probes at offsets much larger than the beam widths, is highly sensitive to in-plane heat flow. Here, we extend the analysis of BO-FDTR in three respects. First, we develop a multilayer Green's function analysis that accounts for the finite heater length and, by restricting the fit to large offsets with a free constant at each frequency, the analysis becomes insensitive to the beam widths. For gold-coated glass, a crossover between gold-dominated and glass-dominated lateral heat flow enables the simultaneous determination of the thermal conductivities of transducer and substrate. Furthermore, we present an empirical criterion predicting the frequency at which this crossover occurs. Second, line- and point-shaped heaters on a \SI{2}{\micro\meter} thick Si membrane yield diffusivities that agree to within \SI{5}{\%}, and their independent extraction from amplitude and phase provides an internal validation. We further establish the minimum heater line length for undistorted phase and amplitude trends, which amounts to approximately ten and four thermal penetration depths, respectively. This material-independent design rule quantitatively explains the low-frequency deviations observed on two membranes with very different diffusivities. Third, we introduce an ultrathin, non-percolating gold nanoparticle transducer layer that ensures sample-dominated in-plane heat transport, preserving a single-material analysis for transparent samples, as demonstrated for a \SI{50}{\nano\meter} thick SiN$_\mathrm{x}$ membrane.
\end{abstract}


\begin{highlights}
\item Line-shaped heater reduces the dimensionality of heat flow
\item Minimum heater line length of about ten thermal penetration depths
\item Robust analysis of FDTR amplitude and phase, insensitive to spot size and shape
\item Thermally negligible gold transducer by nanoparticulation
\end{highlights}


\maketitle


\section{Introduction}\label{sec:Sec1}
Reliable thermal characterization becomes increasingly challenging as materials incorporate small characteristic dimensions, layered architectures, and anisotropic transport properties. Since no single measurement approach is universally suited to all material systems, methods that are versatile, reliable, and not overly sophisticated are particularly sought after.
Electrical methods, such as the $3\omega$ \cite{Cahill.1990,BorcaTasciuc.2001,Dames.2013} or the suspended microbridge method \cite{Shi.2003}, provide high sensitivity and well-defined heating geometries, but require careful microfabrication for each sample. Infrared techniques, such as lock-in thermography or photothermal radiometry with spatial offset, enable non-contact recording of the spatial distribution of the AC temperature rise. However, probing small length scales is prone to signal distortions caused by IR diffraction and by the nonlinearity of the IR emission. \cite{Bisson.1998,Paoloni.2002,Paoloni.2002b} Larger thermal penetration depths alleviate this problem, but require larger samples to avoid artifacts caused by the sample edges. \cite{Mendioroz.2009,Philipp.2019}

Thermoreflectance methods, namely time- and frequency-domain thermoreflectance (TDTR and FDTR, respectively), offer a particularly versatile alternative: they are non-contact, require no microfabrication, and are suitable for small samples and cryogenic measurements. FDTR, in particular, is experimentally accessible owing to its continuous-wave implementation. \cite{Schmidt.2009} In the standard implementation, pump and probe beams are coaxially aligned, and in FDTR, the thermal properties are determined from the frequency dependence of the thermoreflectance phase lag. However, if several sample properties are unknown, the sensitivities to the individual parameters can be correlated. Moreover, the sensitivity to lateral heat flow is usually low due to the highly conductive transducer layer on top of the sample. \cite{Qian.2020} In addition, accurate results require precise knowledge of the beam sizes and of the properties of the metal transducer. \cite{Schmidt.2009,Kirsch.2024,Akura.2025}

To overcome these limitations, beam-offset (BO) variants of the thermoreflectance techniques have been developed, in which the heating and probing locations are spatially separated. The offset provides an additional degree of freedom and improves the sensitivity to in-plane heat flow. Feser \textit{et al.} extended the multilayer Green's function description of thermoreflectance measurements to include beam offsets and arbitrary beam shapes. \cite{Feser.2012,Feser.2014} Beam-offset approaches can be distinguished by how they address the influence of the beam widths, which in turn determines the choice of frequency and offset ranges. Most works employed small offsets of a few \unit{\micro\meter} and frequencies ranging from tens of \unit{\kilo\Hz} to tens of \unit{\mega\Hz}, and extract the thermal properties by fitting the Green's function solution to the measured thermal response. \cite{Rodin.2017,Jiang.2018b,Rahman.2018,Qian.2020,Tang.2021,Akura.2025} In this regime, the beam widths must be accurately accounted for in the analysis. For example, beam-offset FDTR (BO-FDTR) has been used to determine the full in-plane thermal conductivity tensor of materials lacking in-plane symmetry by combining measurements at different sample orientations. \cite{Tang.2021} Alternatively, Fournier \textit{et al.} employed offsets substantially larger than the beam widths, usually in combination with lower frequencies. \cite{Fournier.2018,Fournier.2020} At sufficiently large offsets, the influence of the beam profiles is strongly reduced, so that the spatial decay and phase accumulation of the thermal wave can be interpreted more directly and with simpler analytical models.

A further degree of freedom is the shape of the heat source. Elongated heaters have the potential to partially (or completely, depending on their precise shape) suppress the contribution of one in-plane direction and thereby provide thermal direction selectivity. Elliptical heaters have been employed in combination with rather small beam offsets. \cite{Jiang.2018b,Tang.2021} Line-shaped heaters go one step further: for a sufficiently long line with uniform power distribution, heat flow parallel to the line becomes negligible, which reduces the dimensionality of the heat flow by one and simplifies the analysis. This concept was implemented in FDTR as anisotropic thermoreflectance thermometry (ATT), in which the line-shaped heater is generated with a holographic diffractive optical element. \cite{Perez.2022} The advantages of elongated heaters have also been recognized in related techniques. \cite{Wolf.2004,Bedoya.2024} Xu \textit{et al.} subsequently combined this line-shaped heater with large beam offsets in BO-FDTR. \cite{Xu.2023,Xu.2024} Throughout this publication, BO-FDTR refers to this line-heater configuration unless a point-like heater is explicitly specified. BO-FDTR with a line heater resembles the $3\omega$ method with separate heating and sensing lines \cite{Ramu.2012,OrdonezMiranda.2023}, with the advantage that the offset can be varied easily. Moreover, the reduced heat flow dimensionality of an effectively one-dimensional line source leads to a slower spatial decay of the thermal wave, so that measurements at larger offsets can be performed with good signal quality.

In this work, we present an advanced analysis of BO-FDTR and establish its validity for both quasi-2D and 3D systems, i.e., thin membranes and bulk samples. For thin membranes, analytical solutions for periodic heating permit a direct and independent extraction of the in-plane thermal diffusivity from the spatial evolution of the amplitude and of the phase, and the agreement between both values provides an internal validation. We compare the thermal response obtained with a point-like and a line-shaped heater on the same Si membrane. The two heater geometries give rise to 2D and 1D heat flow, respectively, and the agreement between the resulting diffusivities further validates the approach. In this context, we also quantify how the finite length of the heater line affects the thermal response, which provides guidelines for the analysis and the experimental design. For bulk samples, we demonstrate that BO-FDTR is sensitive to the conductivity of the sample even when a metallic transducer dominates the thermal response. To this end, we develop a multilayer analysis that accounts for the finite heater length and, by restricting the fit to large offsets with a free constant at each frequency, is insensitive to the laser beam widths. Applied to a gold-coated glass substrate, this analysis enables the simultaneous determination of the thermal conductivities of transducer and substrate. Finally, we show that an ultrathin, non-percolating gold nanoparticle transducer can be used to improve the sensitivity of BO-FDTR for samples with low thermal conductivity. Since the nanoparticles inhibit in-plane heat transport within the transducer, the thermal response remains governed by the sample itself. This simplifies the analysis and enhances the sensitivity to in-plane heat flow, as known for transducer-free beam-offset measurements. \cite{Fournier.2018,Qian.2020,Xu.2023} In addition, the semitransparent nanoparticle transducer enables measurements on optically transparent samples without the need for patterned metal transducers. \cite{Xu.2023} All of these developments aim to extend the capabilities and reduce the uncertainty of thermoreflectance measurements without significantly increasing the experimental cost or complexity compared to standard FDTR. Although the samples investigated here are thermally isotropic, the direction selectivity of line heating makes the approach readily extendable to anisotropic materials by performing offset scans perpendicular to differently oriented heater lines.
\section{Solutions for the AC temperature rise in membrane and multilayer geometries}\label{sec:Sec2}
This section aims at giving an overview of the equations describing the oscillating component of the temperature rise $\tilde{T}$ (AC temperature rise) that arises when a harmonically oscillating heat source is applied to various sample geometries. For conciseness, we focus solely on the dependence of $\tilde{T}$ on the spatial offset and leave out constant prefactors, since they do not affect the offset trends studied in the present work. More detailed derivations for the respective problems can be found elsewhere \cite{Carslaw.2008,Cahill.1990,Mendioroz.2009,Fournier.2020,Xu.2023}. All analytical solutions provided in this section can easily be adapted to support thermal anisotropy in the sample. \cite{Feser.2014, Mendioroz.2009}

\begin{figure}
  \centering

    \begin{subfigure}[c]{0.24\textwidth}
      \includegraphics[width=\linewidth]{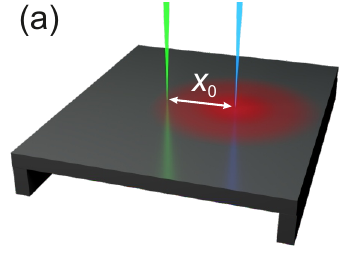}
    \end{subfigure}
    \begin{subfigure}[c]{0.24\textwidth}
      \includegraphics[width=\linewidth]{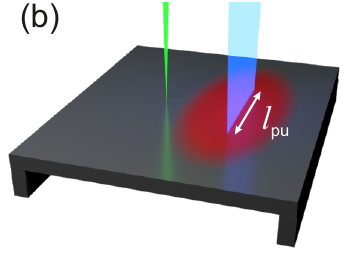}
    \end{subfigure}
    \begin{subfigure}[c]{0.35\textwidth}
      \includegraphics[width=\linewidth]{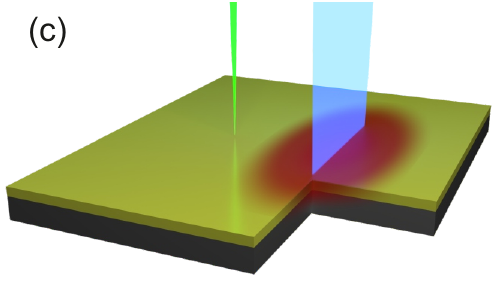}
    \end{subfigure}

        \caption{Schematic of the beam-offset measurement geometries. (a) Point-like heater (blue) and point-like probe (green) separated by the offset $x_0$ (point-heater BO-FDTR). On a thermally thin membrane, heat spreads radially within the membrane plane (2D heat flow). (b) Line-shaped heater of length $l_\mathrm{pu}$ and point-like probe at the offset $x_0$, measured perpendicular to the heater line (line-heater BO-FDTR). For a sufficiently long line, heat flows only perpendicular to the line (1D heat flow in a thin membrane). (c) Same configuration as in (b) for a bulk substrate coated with a continuous gold transducer, which requires a multilayer analysis. Part of the multilayer sample is cut out to illustrate the heat flow into the bulk.}
    \label{fig:Fig1}
\end{figure}

\subsection{1D heat flow geometry}\label{sec:Sec2_1}
We consider first a free-standing sample with a thickness $d$ that is small compared to the thermal penetration depth $\mu$ ($d \ll \mu$). In this case, the temperature equilibration across the sample thickness is much faster than the period of the heating modulation. The temperature can then be considered uniform across the thickness, and heat flow in the cross-plane direction can be neglected. Consequently, when a point heat source (e.g., a focused Gaussian beam, see Fig.~\ref{fig:Fig1}a) is used, the heat flow can be treated as 2D. \cite{Mendioroz.2009,Philipp.2019,Ishizaki.2019} If, instead, a line-shaped heat source with uniform power distribution along its length is used (see Fig.~\ref{fig:Fig1}b), the dimensionality of the heat flow is further reduced, since no temperature gradients exist in the direction parallel to the line. \cite{Wolf.2004,Xu.2023,Bedoya.2024} In this case, the heat flow in the sample is described by the 1D heat diffusion equation:
\begin{equation}
    D \frac{\partial^2 T(x_0,t)}{\partial x_0^2} - \frac{\partial T(x_0,t)}{\partial t} = - \frac{Q_V(x_0,t)}{\rho C_p}
    \label{eq:Eq2_1_1}
\end{equation}
where $T(x_0,t)$ is the temperature, $t$ is the time, and $x_0$ is the distance between the probe position and the heater line on the membrane surface, measured perpendicular to the line. $Q_V$ is the volumetric heating power, and the material properties are the thermal diffusivity $D$, the density $\rho$, and the specific heat capacity $C_p$. \par
The time dependence of the temperature field is dictated by that of the heat source. In a frequency-domain experiment, the heat source is modulated at a fixed frequency, and the quantity of interest is, therefore, the oscillating component of the temperature rise, $\tilde{T}$. Assuming that heat is injected only at $x_0=0$ and that $Q_V$ oscillates harmonically in time at the angular frequency $\omega = 2 \pi f$, the frequency-domain solution of Eq.~\ref{eq:Eq2_1_1} yields the AC temperature rise $\tilde{T}(x_0,f)$: \cite{Mendioroz.2009, Xu.2023}
\begin{equation}
    \tilde{T} \propto \exp \left( -qx_0 \right)
    \label{eq:Eq2_1_2}
\end{equation}
where $q=\sqrt{\tfrac{i\omega}{D}}$ is the complex thermal wavenumber. Its magnitude is inversely related to the characteristic length of the temperature oscillations, i.e., the thermal penetration depth $\mu = \sqrt{\tfrac{2D}{\omega}}$. \par
In an FDTR experiment, the signal is detected with a lock-in amplifier. The measured quantities are, therefore, the signal amplitude $A \propto |\tilde{T}|$ and the phase lag of the signal with respect to the thermal excitation, $\phi = \arctan \left( \tfrac{\Im(\tilde{T})}{\Re(\tilde{T})} \right)$. Using the relation $\sqrt{i} = \pm \tfrac{1+i}{\sqrt{2}}$, where the positive root is chosen such that $\tilde{T}$ decays with distance, one obtains $q = (1+i)/\mu$. The real part of $q$ governs the exponential decay of the amplitude, whereas the imaginary part governs the linear accumulation of the phase lag. Both $\ln{A}$ and $\phi$ are thus linear in $x_0$, and $D$ can be extracted independently from the measured amplitude and phase:
\begin{equation}
    \frac{\partial \ln{A}}{\partial x_0} = -\sqrt{\tfrac{\omega}{2D_A}} ; \qquad \frac{\partial \phi}{\partial x_0} = -\sqrt{\tfrac{\omega}{2D_\phi}} \qquad \text{\cite{Wolf.2004}}
    \label{eq:Eq2_1_3}
\end{equation}
In the ideal case, both slopes are identical and equal to $-1/\mu$. Comparing the independently obtained diffusivities $D_A$ and $D_\phi$ therefore serves as an internal validation mechanism, since differences between them indicate experimental artifacts or poorly satisfied model assumptions (see Sec.~\ref{sec:Sec2_3}). Moreover, their geometric mean $D_\mathrm{product} = \sqrt{D_A D_\phi}$ is a robust measure that compensates for the effect of heat losses. As a general tendency, heat losses steepen the amplitude slope and flatten the phase slope, but the product of both slopes remains equal to $\omega/(2D)$, independently of the heat loss coefficient. We refer to this combined analysis of amplitude and phase as the ``product method''. \cite{Fabbri.1995,Wolf.2004,Pradere.2006,Mendioroz.2009,Philipp.2019}
\subsection{2D heat flow geometry}\label{sec:Sec2_2}
In this section, we consider the case of 2D heat flow, which arises in two experimentally relevant configurations. The first is a sample that is thermally thin in one spatial dimension (quasi-2D geometry) and heated with a point heater (see Fig.~\ref{fig:Fig1}a). Since the temperature is uniform across the sample thickness, heat can only spread radially within the sample plane. The second is a bulk sample heated with a line-shaped heater of uniform power distribution focused onto its surface. In this case, the absence of temperature gradients parallel to the heater line confines the heat flow to the plane perpendicular to it. In both configurations, the problem is cylindrically symmetric with respect to the heater, and the heat flow is described by Eq.~\ref{eq:Eq2_2_1}. Therefore, we replace the Cartesian distance by the radial distance $r$ from the heater, which at the sample surface corresponds to the offset $x_0$ between heater and probe.

\begin{equation}
    \frac{1}{r} \frac{\partial}{\partial r} \left( D \cdot r \frac{\partial T(r,t)}{\partial r} \right) - \frac{\partial T(r,t)}{\partial t} = - \frac{Q_V(r,t)}{\rho C_p}
    \label{eq:Eq2_2_1}
\end{equation}

The theory of such heating geometries is well established in the context of the $3\omega$ technique \cite{Cahill.1990} and lock-in IR thermography. \cite{Mendioroz.2009} If the thermal conductivity is isotropic and the harmonically modulated heating occurs only at $r=0$, the solution is given by the modified Bessel function of the second kind of order zero, $K_0$. \cite{Carslaw.2008} At large distances from the heater ($r \gg \mu$), $K_0$ can be approximated by its asymptotic form, \cite{Abramowitz.1965} which makes the relation to the 1D solution in Eq.~\ref{eq:Eq2_1_2} apparent:

\begin{equation}
    \tilde{T} \propto K_0(qr) \overset{r \gg \mu}{\approx} \sqrt{\frac{\pi}{2q}} \frac{\exp (-qr)}{\sqrt{r}}
    \label{eq:Eq2_2_2}
\end{equation}

The asymptotic form contains the same exponential term $\exp(-qr)$ as the 1D solution, complemented by the geometric factor $r^{-1/2}$, which accounts for the radial spreading of heat. Consequently, the thermal diffusivity can again be extracted from the offset dependence of the measured amplitude and phase lag: fitting the data based on Eq.~\ref{eq:Eq2_2_2} directly yields $D_A$ and $D_\phi$. Since the asymptotic form is only valid far from the heater, the fits are performed with the full $K_0$ solution (see Sec.~\ref{sec:Sec3_3}). For membranes, the ``product method'' compensates for heat losses in the same way as in the 1D heat flow case. \cite{Mendioroz.2009} \par
For completeness, we note that in the case of 3D heat flow, such as a point heater on a bulk sample, $\tilde{T}$ obeys \cite{Fournier.2020}

\begin{equation}
    \tilde{T} \propto \frac{\exp (-qr)}{r}
    \label{eq:Eq2_2_3}
\end{equation}

Hence, as the heat flow dimensionality increases from 1D to 2D or 3D, the phase slope at sufficiently large distances from the heater remains $-1/\mu$, whereas the amplitude decays faster due to an additional geometric factor of $r^{-1/2}$ or $r^{-1}$, respectively. This is because the geometric factors are real and therefore only affect the amplitude. Any complex prefactor, such as $\sqrt{\pi/2q}$ in Eq.~\ref{eq:Eq2_2_2}, is independent of $r$ and merely shifts the phase by a constant. The phase slope is, therefore, determined solely by the exponential term, which is common to all three cases. Note, however, that for geometries deviating from these three ideal cases, the phase slope may differ from $-1/\mu$ (see, e.g., Sec.~\ref{sec:Sec4_3}).

\subsection{Limitations of the simple heat flow dimensionality treatments}\label{sec:Sec2_3}
The analytical solutions for $\tilde{T}$ presented above are useful for understanding the general trends in harmonic heating experiments and provide simple analysis routines for specific measurement geometries. However, they rely on idealized measurement conditions. For any real experiment, it must, therefore, be verified that the relevant assumptions are sufficiently well satisfied on the length scale probed by the experiment, which is set by the thermal penetration depth $\mu$ and the range of offsets. Depending on the measurement geometry, these assumptions are:
(a) the $1/e^2$ radii of the heater and probe beams, $w_\mathrm{pu}$ and $w_\mathrm{pr}$, are negligible;
(b) the heater line length $l_\mathrm{pu}$ can be considered infinite;
(c) the lateral sample size can be considered infinite;
(d) the sample thickness $d$ can be treated either as thermally thin or as semi-infinite;
(e) heat losses to the surroundings, e.g., via convection or radiation, are negligible; and
(f) heating and probing occur at the sample surface, or the optical penetration depth has a negligible effect on the signal.
If one of these assumptions is violated, the offset dependence of the amplitude and phase deviates from the ideal trends derived in Secs.~\ref{sec:Sec2_1} and \ref{sec:Sec2_2}, and the extracted diffusivities become biased. To assess whether the respective assumptions are valid, Tab.~\ref{tab:Tab1} summarizes useful criteria from the literature together with observations from our own work. Assumption (f) is discussed separately in Sec.~\ref{sec:Sec4_2} in the context of the semitransparent gold nanoparticle transducer.

{
\setlength{\tabcolsep}{3pt}
\renewcommand{\arraystretch}{1.4}

\begin{table}
\caption{Criteria for assessing whether the assumptions of the analytical models are valid for a given measurement geometry.}
\label{tab:Tab1}
\begin{tabular*}{\tblwidth}{@{}P{2.3cm}P{2.3cm}P{10.3cm}X{1cm}@{}}
\toprule
 Assumption & Criterion & Notes & Ref. \\ 
\midrule
$w_\mathrm{pu}$ and $w_\mathrm{pr}$ negligible & $x_0 > 2(w_\mathrm{pu} + w_\mathrm{pr})$ & Only the influence of $w$ on the slopes, i.e., on the trends with offset, becomes negligible. The absolute phase and amplitude values still depend on $w$ (see Fig.~\ref{fig:Fig5}c,f). &  This work\\
$l_\mathrm{pu}$ infinite & $l_\mathrm{pu} \gtrsim 4.7 \cdot \mu$ & Derived for a specific $3 \omega$ measurement geometry; depends on the probing position. & \cite{Jacquot.2002} \\
$l_\mathrm{pu}$ infinite & $l_\mathrm{pu} \gtrsim 10 \cdot \mu$ (phase), $l_\mathrm{pu} \gtrsim 4 \cdot \mu$ (amplitude) & For BO-FDTR with offsets up to \SI{100}{\micro\meter}. The criterion becomes stricter when larger offsets are included; for a multilayer sample, $\mu$ refers to the substrate. For more details, see Sec.~\ref{sec:Sec4_3}. & This work\\
lateral sample size infinite & $\Delta x_\mathrm{edge} > 2.75 \cdot \mu$ & $\Delta x_\mathrm{edge}$ is the lateral distance between the sample edge and the heated or probed spot closest to it. & \cite{Ishizaki.2019} \\
$d$ thermally thin & $d < \mu / 2$ & Reduces the heat flow dimensionality by one. & \cite{Ishizaki.2019} \\
$d$ semi-infinite & $d \gg \mu$ & The sample bottom can be treated as adiabatic, since the thermal wave has decayed before reaching it. & \cite{Mendioroz.2009} \\
heat losses negligible & $p < \SI{1e-2}{\milli\barunit}$ & Especially at low frequencies and for thin samples, beam-offset measurements should be performed under vacuum to suppress convective and conductive losses through the surrounding gas. Remaining radiative losses can be compensated for via the ``product method''. & \cite{Mendioroz.2009} \\
\bottomrule
\end{tabular*}
\end{table}

}

\subsection{Surface-heated multilayer stack}\label{sec:Sec2_4}
For cases without a well-defined heat flow dimensionality, e.g., multilayer samples, finite heater lines, or offsets comparable to the beam widths, we employ the algorithm presented by Feser \textit{et al.} \cite{Feser.2012,Feser.2014} This Green's-function-based approach yields the AC temperature response of a multilayer sample and accounts for the intensity distributions of the pump and probe beams, $p(x,y)$ and $s(x,y)$, as well as for their relative position. We denote the in-plane directions perpendicular and parallel to the heater line by $x$ and $y$, respectively, and the corresponding wavenumbers in Fourier space by $\xi$ and $\eta$. Assuming that the pump is absorbed and the probe is reflected only at the top surface of the sample, the AC temperature rise weighted by the spatial distribution of the probe beam, $\tilde{T}(f,x_0)$, is given by \cite{Feser.2014}
\begin{equation}
    \tilde{T}(f, x_0) \propto \int_{-\infty}^\infty \int_{-\infty}^\infty \hat{G}(f, \xi, \eta) \hat{P}(\xi, \eta) \hat{S}(x_0, \xi, \eta) \mathrm{d}\eta \, \mathrm{d}\xi
    \label{eq:Eq2_4_1}
\end{equation}
where $\hat{P}(\xi, \eta)$ and $\hat{S}(x_0, \xi, \eta)$ are the Fourier transforms of the pump and probe intensity distributions, respectively. $\hat{G}(f, \xi, \eta)$ is the Green's function describing the surface temperature response to a harmonically oscillating point source, which is obtained via the transfer matrix technique of Feldman. \cite{Feldman.1999, Feser.2014} \par
Along the heater line, the pump intensity profile can be approximated by a top-hat function of length $l_\mathrm{pu}$, as given in Eq.~\ref{eq:Eq2_4_2}. Its Fourier transform is the cardinal sine function (Eq.~\ref{eq:Eq2_4_3}):
\begin{equation}
    p(y) \propto \begin{cases} 1, & |y|\leq l_\mathrm{pu}/2,\\ 0, & |y|> l_\mathrm{pu}/2. \end{cases}
    \label{eq:Eq2_4_2}
\end{equation}
\begin{equation}
    \hat{p}(\eta) \propto \frac{\sin(\eta l_\mathrm{pu} / 2)}{\eta l_\mathrm{pu} / 2} = \operatorname{sinc} \left( \frac{\eta l_\mathrm{pu}}{2} \right)
    \label{eq:Eq2_4_3}
\end{equation}
For a Gaussian profile with $1/e^2$ radius $w$ (Eq.~\ref{eq:Eq2_4_4}), the Fourier transform is again a Gaussian (Eq.~\ref{eq:Eq2_4_5}):
\begin{equation}
    p(x) \propto \exp \left( \frac{-2x^2}{w^2} \right)
    \label{eq:Eq2_4_4}
\end{equation}
\begin{equation}
    \hat{p}(\xi) \propto \exp \left( \frac{-w^2\xi^2}{8} \right)
    \label{eq:Eq2_4_5}
\end{equation}
The pump beam ($1/e^2$ radius $w_\mathrm{pu}$) is described by a Gaussian perpendicular to the heater line and by a top-hat function ranging from $y=-l_\mathrm{pu}/2$ to $y=l_\mathrm{pu}/2$ along the line:
\begin{equation}
    \hat{P} \propto \operatorname{sinc} \left( \frac{\eta l_\mathrm{pu}}{2} \right) \cdot \exp \left( \frac{-w_\mathrm{pu}^2\xi^2}{8} \right)
    \label{eq:Eq2_4_6}
\end{equation}
The probe beam ($1/e^2$ radius $w_\mathrm{pr}$) is Gaussian in both in-plane directions and displaced by the offset $x_0$ from the pump line. According to the Fourier shift theorem, this displacement enters as a phase factor $\exp(i \xi x_0)$:
\begin{equation}
    \hat{S} \propto \exp \left( \frac{-w_\mathrm{pr}^2(\xi^2 + \eta^2)}{8} \right) \cdot \exp \left(i \xi x_0 \right)
    \label{eq:Eq2_4_7}
\end{equation}
For in-plane isotropic layers, $\hat{G}$ depends only on $\sqrt{\xi^2 + \eta^2}$. Consequently, all terms in $\hat{G}$, $\hat{P}$, and $\hat{S}$ except for the offset term $\exp(i \xi x_0)$ are even functions of $\xi$ and $\eta$. The imaginary part of the offset term, $\sin(\xi x_0)$, is odd in $\xi$ and therefore cancels upon integration, so the offset term reduces to $\cos(\xi x_0)$ and the integration can be restricted to positive wavenumbers. We thus obtain the AC temperature rise as
\begin{equation}
    \tilde{T}(f, x_0) \propto \int_0^\infty \exp \left( \frac{-(w_\mathrm{pu}^2 + w_\mathrm{pr}^2)\xi^2}{8} \right) \cdot \cos(\xi x_0) \int_0^\infty \hat{G}(f, \xi, \eta) \cdot \operatorname{sinc} \left( \frac{\eta l_\mathrm{pu}}{2} \right) \cdot \exp \left( \frac{-w_\mathrm{pr}^2\eta^2}{8} \right) \mathrm{d}\eta \, \mathrm{d}\xi
    \label{eq:Eq2_4_8}
\end{equation}
\section{Experimental section}\label{sec:Sec3}
\subsection{Beam-offset FDTR setup}\label{sec:Sec3_1}
The BO-FDTR measurements followed the experimental procedure described by Xu \textit{et al.} \cite{Xu.2023} The experimental setup is illustrated in Fig.~S1. We used a pump laser with a wavelength of $\lambda_\mathrm{pu} = \SI{405}{nm}$ (Omicron LuxX.HSA) and a probe laser with a wavelength of $\lambda_\mathrm{pr} = \SI{532}{nm}$ (Cobolt SAMBA series). The pump intensity was harmonically modulated (intracavity modulation) at frequencies between \SI{63}{\Hz} and \SI{100}{\kilo\Hz} using a function generator (Rigol DG5332), and the pump beam was fiber-coupled to improve its beam quality. The pump power was adjusted for each sample in the \unit{\milli\watt} range to obtain a temperature oscillation of several \unit{\kelvin} at the sample. To keep DC heating by the probe low, its power was set to approximately \SI{100}{\micro\watt}. The pump and probe beams were combined using a dichroic beam splitter and focused onto the sample through an objective lens (Mitutoyo MY10X-803). To generate a line-shaped heater, we inserted a custom-designed holographic diffractive optical element (HOLO/OR Ltd.) into the pump path before the dichroic beam splitter. The pump beam was expanded to fill the input aperture of the diffractive optical element, which yielded a line of length $l_\mathrm{pu} = \SI{400}{\micro\meter}$ with uniform intensity along the line and a Gaussian profile perpendicular to it with a $1/e^2$ radius of approximately $w_\mathrm{pu} = \SI{3}{\micro\meter}$. The probe beam was expanded to fill the input aperture of the objective lens, resulting in a diffraction-limited spot with a $1/e^2$ radius of approximately $w_\mathrm{pr} = \SI{1}{\micro\meter}$. The probe light reflected from the sample, together with a small fraction of the reflected pump light, retraced its path through the dichroic beam splitter and was directed to a photodetector by a 90:10 (R:T) beam splitter.

Due to the thermoreflectance effect, the reflected probe beam contains a small intensity-modulated component, which constitutes the FDTR signal. The leaked pump light was used as a reference signal, since its phase contains the instrumental phase shifts of the detection chain but no thermal contribution. Mechanically switchable notch filters for the respective wavelengths were used to select which of the two signals was measured. To improve the signal quality of the probe measurements at low frequencies, we used an AC-coupled balanced photodetector (Thorlabs PDB210A/M-AC-SP). \cite{Yang.2013} The second input of the detector was fed with a portion of the probe beam that was split off before the probe reached the sample. This balance beam was attenuated such that its power at the detector matched that at the main detector input, and the optical path lengths of the signal and balance paths were matched to within \SI{1}{\centi\meter}. This differential detection suppresses the laser intensity noise associated with the large DC background of the reflected probe beam, which would otherwise mask the small thermoreflectance signal. When measuring the pump reference, balancing is not necessary, since this signal is already predominantly AC.
The output of the balanced photodetector was amplified with a low-noise amplifier (FEMTO DHPVA-201), and the amplitude and phase of the signal at the pump modulation frequency were measured with a lock-in amplifier (Zurich Instruments HF2LI). From the separate measurements of the FDTR signal and the pump reference, the thermal phase lag is obtained as $\phi = \phi_\mathrm{pr} - \phi_\mathrm{pu}$, which removes the instrumental phase shifts common to both measurements. If the thermoreflectance coefficient $\partial R / \partial T$ of the sample surface is negative, $\phi$ must additionally be corrected by \SI{180}{\degree}. The offset $x_0$ between pump and probe was introduced using a steerable mirror in the pump beam path. We calibrated the mirror by measuring the beam offset as a function of the mirror deflection angle with a CMOS camera placed in the focal plane of the objective.
The frequency and offset ranges of each measurement were chosen according to the criteria in Tab.~\ref{tab:Tab1}. In addition, the maximum offset is limited by the requirement of a sufficient FDTR signal, particularly at high frequencies, where the thermal penetration depth is small and the signal decays over short distances. The lock-in detection scheme, in turn, sets a practical lower frequency limit due to the long integration times required at low frequencies. In particular, the experimental conditions were chosen such that the Si and SiN$_\mathrm{x}$ membranes were thermally thin and the influence of the sample edges was negligible. The influence of the pump and probe beam widths was eliminated by using only data at sufficiently large offsets, combined with fitting procedures that remove the sensitivity to the beam widths. All measurements were performed under vacuum ($< \SI{1e-2}{\milli\barunit}$) to reduce heat losses from the sample surfaces. \cite{Mendioroz.2009}

\subsection{Sample preparation}\label{sec:Sec3_2}
Three samples were investigated in the present work: a \SI{2}{\micro\meter} thick Si membrane with a lateral width of \SI{5}{\milli\meter}, a \SI{50}{\nano\meter} thick low-stress SiN$_\mathrm{x}$ membrane grown by low-pressure chemical vapor deposition (LPCVD) with a lateral width of \SI{1}{\milli\meter} (both purchased from Norcada Inc.), and a \SI{2}{\milli\meter} thick piece of soda-lime glass. The Si membrane was measured as purchased, i.e., without a transducer, relying on the thermoreflectance of Si itself. The SiN$_\mathrm{x}$ membrane was coated with a layer of gold nanoparticles, which formed during the thermal evaporation of a small amount of gold. The nominal thickness of the deposited gold was \SI{5}{\nano\meter}, as monitored with a quartz crystal microbalance. The nanoparticle coating gave the otherwise transparent SiN$_\mathrm{x}$ membrane a blue tint. The non-percolating nature of the nanoparticle coating was verified by scanning electron microscopy (SEM) and electrical resistivity measurements. Further details on the characterization of the gold nanoparticle coating are given in Sec.~S2. The soda-lime glass sample was coated with a \SI{40}{\nano\meter} thick gold transducer layer on top of a \SI{5}{\nano\meter} thick titanium adhesion layer.
\subsection{Fitting of the beam-offset thermoreflectance signal}\label{sec:Sec3_3}
For the membrane samples, the thermal diffusivity was extracted separately for each frequency by fitting the offset dependence of the amplitude and of the phase, which yields $D_A$ and $D_\phi$, respectively. For the line-shaped heater, which leads to 1D heat flow, linear fits of $\ln{A}(x_0)$ and $\phi(x_0)$ were applied according to Eq.~\ref{eq:Eq2_1_3}. For the point-like heater, which leads to 2D heat flow, the fits were based on the full $K_0$ Bessel function solution (Eq.~\ref{eq:Eq2_2_2}). In both cases, we used the ``product method'' to obtain the more reliable diffusivity $D_\mathrm{product}$. \cite{Mendioroz.2009}
For the glass sample with a continuous gold transducer, the thermal conductivities of the gold thin film and of the glass substrate were extracted by fitting the multilayer model in Eq.~\ref{eq:Eq2_4_8} to the line-heater BO-FDTR data. The gold film thickness for the multilayer model was $d_\mathrm{Au} = \SI{45}{\nano\meter}$ and the beam properties were $l_\mathrm{pu} = \SI{400}{\micro\meter}$, $w_\mathrm{pu} = \SI{3}{\micro\meter}$ and $w_\mathrm{pr} = \SI{1}{\micro\meter}$. $C_p$ and $\rho$ of the soda-lime glass were set to \SI{800}{\joule\kilogram^{-1}\kelvin^{-1}} and \SI{2530}{\kilogram\meter^{-3}} \cite{Touloukian.1979}, and for gold, the accepted bulk literature value $C_p \cdot \rho = \SI{2.48}{\mega\joule\meter^{-3}\kelvin^{-1}}$ can be used. \cite{Kirsch.2024} The complete phase and amplitude data at all frequencies and all considered offsets were fitted simultaneously. To demonstrate that two free parameters can reliably be extracted from the fit, we calculated the model sensitivities (see Sec.~\ref{sec:Sec4_4}).
In all fitting procedures, a constant shift of $\phi$ and $\ln{A}$ was allowed at each frequency. Since the analytical solutions in Sec.~\ref{sec:Sec2} are only defined up to a constant prefactor, and since the influence of the beam widths reduces to such a constant at sufficiently large offsets (see Tab.~\ref{tab:Tab1}), these free constants absorb both effects without affecting the extracted slopes. To avoid distortions of the fits, we omitted data at high frequencies and large offsets, where noise impairs the signal quality. Data measured close to the heater were also disregarded, since the signal trends there are sensitive to the beam widths. Further details on the convergence of the numerical integrations and on the fitting procedures are given in sections~S3 and S5 of the Supplementary Information.

\section{Results and discussion}\label{sec:Sec4}
We demonstrate the versatility and precision of the BO-FDTR method and of the described analysis approaches with experimental results for three different samples: a \SI{2}{\micro\meter} thick Si membrane, a \SI{50}{\nano\meter} thick SiN$_\mathrm{x}$ membrane, and a two-layer sample consisting of a bulk glass substrate coated with a gold transducer layer. In addition, we perform numerical calculations of the BO-FDTR response to rationalize the influence of the finite heater line length.

\subsection{Silicon membrane}\label{sec:Sec4_1}
\begin{figure*}
    \centering

    \begin{subfigure}{0.315\textwidth}
      \includegraphics[width=\linewidth]{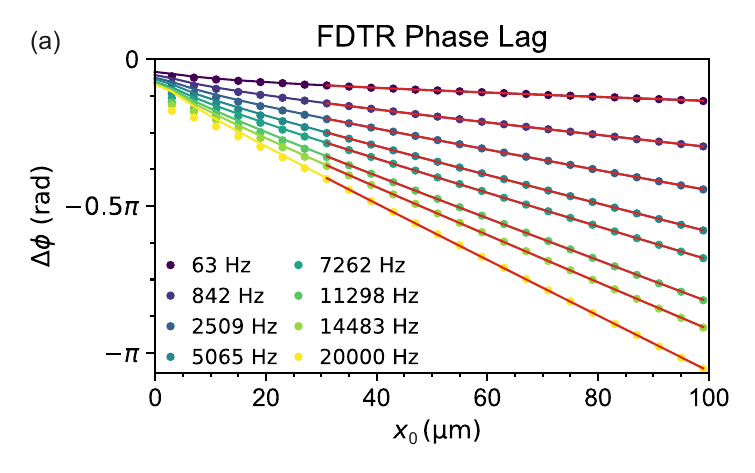}
    \end{subfigure}
    \begin{subfigure}{0.315\textwidth}
      \includegraphics[width=\linewidth]{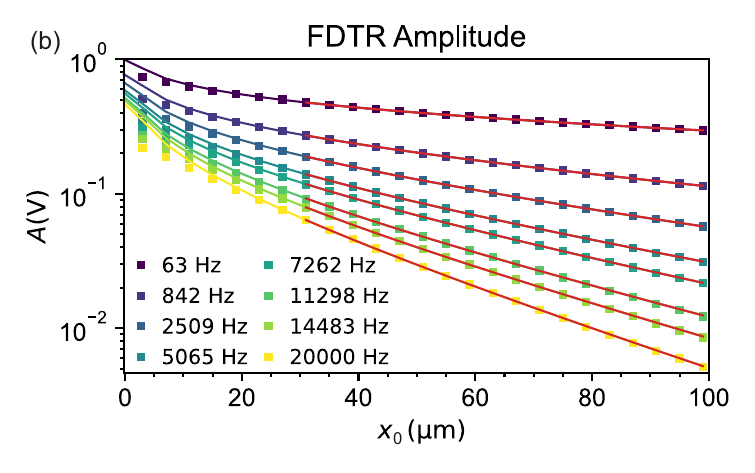}
    \end{subfigure}
    \begin{subfigure}{0.34\textwidth}
      \includegraphics[width=\linewidth]{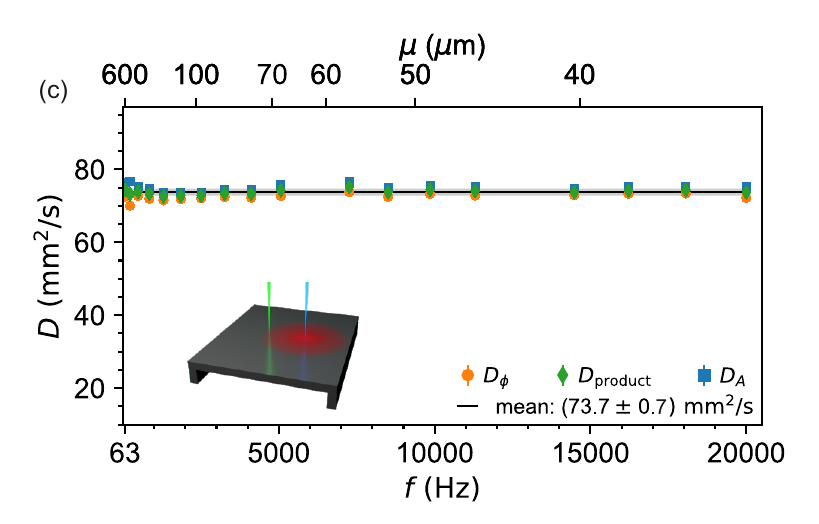}
    \end{subfigure}


    \begin{subfigure}{0.315\textwidth}
      \includegraphics[width=\linewidth]{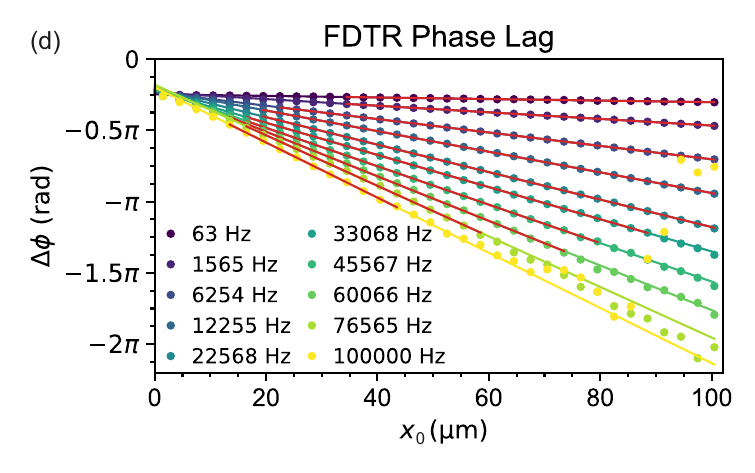}
    \end{subfigure}
    \begin{subfigure}{0.315\textwidth}
      \includegraphics[width=\linewidth]{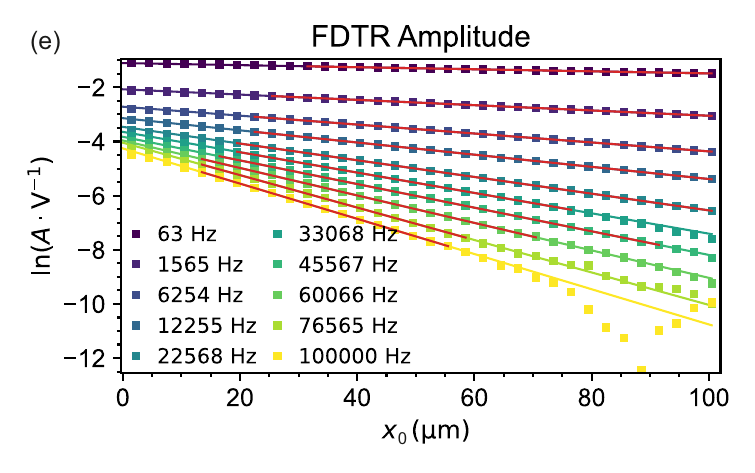}
    \end{subfigure}
    \begin{subfigure}{0.34\textwidth}
      \includegraphics[width=\linewidth]{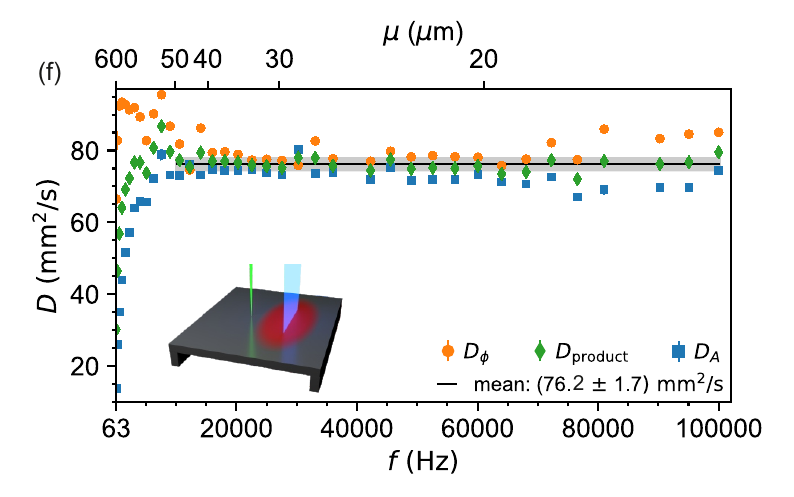}
    \end{subfigure}

    \caption{Beam-offset FDTR results for a \SI{2}{\micro\meter} thick Si membrane. Phase (a) and amplitude (b) in the point-heater geometry, with fits (red lines) based on the $K_0$ solution. (c) Thermal diffusivities extracted from (a) and (b). Phase (d) and amplitude (e) in the line-heater geometry, with fits (red lines) according to the exponential decay. (f) Thermal diffusivities extracted from (d) and (e).}
    \label{fig:Fig2}
\end{figure*}

For the \SI{2}{\micro\meter} thick Si membrane, we studied two heating geometries: a point-like heater (Fig.~\ref{fig:Fig2}a,b), which leads to 2D heat flow, and a line-shaped heater (Fig.~\ref{fig:Fig2}d,e), which reduces the dimensionality to 1D heat flow. For both geometries, the experimental data deviate from the fits at very small offsets. These deviations originate from the finite widths of the heater and probe beams, which cannot be neglected in this region.
The phase and amplitude measured with the point-like heater were used to independently determine the thermal diffusivity of the sample (Fig.~\ref{fig:Fig2}c). The diffusivities $D_\phi$ and $D_A$ obtained from the phase and the amplitude, respectively, coincide with the value obtained via the ``product method'', $D_\mathrm{product} = \SI{73.7}{\milli\meter\squared\per\second}$. Since the ``product method'' compensates for heat losses, this agreement indicates that heat losses are negligible under our measurement conditions. The obtained value corresponds to \SI{83}{\%} of the bulk silicon value and is in good agreement with previous reports. \cite{ChavezAngel.2014, Xu.2023} The reduction of the thermal diffusivity, and hence of the thermal conductivity, with respect to the bulk value is well known. It arises from the scattering of phonons with mean free paths comparable to or longer than the membrane thickness at the membrane surfaces, as described, e.g., by the Fuchs-Sondheimer model (\SI{28}{\%} reduction for a \SI{2}{\micro\meter} Si membrane). \cite{ChavezAngel.2014} \par
The diffusivities obtained with the line-shaped heater (Fig.~\ref{fig:Fig2}f) agree with those obtained with the point-like heater to within \SI{5}{\%}, in the frequency range unaffected by the low-frequency artifact discussed below. Since the two determinations rely on different heat flow geometries and different analytical models, their agreement provides a strong internal validation of both the experimental and the analytical approach. Figs.~\ref{fig:Fig2}c and \ref{fig:Fig2}f also demonstrate that, if an appropriate frequency is selected, the thermal diffusivity can be obtained with good accuracy from a measurement at a single frequency, which offers the potential to significantly reduce the measurement time and complexity. \par
We now turn our attention to the low-frequency region, i.e., to large thermal penetration depths, for the line-shaped heater (Fig.~\ref{fig:Fig2}f). Interestingly, the diffusivities $D_\phi$ and $D_A$ obtained from the phase and the amplitude become frequency dependent in this region and diverge from each other. The onset of this effect occurs at $\mu \gtrsim \SI{40}{\micro\meter}$. Just beyond this threshold, the diffusivity obtained via the ``product method'' is still reasonably accurate, since the deviations of $D_\phi$ and $D_A$ partly compensate each other. At even lower frequencies, corresponding to $\mu \gtrsim \SI{100}{\micro\meter}$, the steepening of the amplitude slopes outweighs the flattening of the phase slopes, and the analysis strongly underestimates $D$. Finite-size effects arising from the sample boundaries can be ruled out as the cause of this artifact. With the heater located at the center of the \SI{5}{\milli\meter} wide membrane and a maximum offset of \SI{100}{\micro\meter}, such effects are expected only when $\SI{2500}{\micro\meter} - \SI{100}{\micro\meter} < 2.75 \cdot \mu$ (see Tab.~\ref{tab:Tab1}), i.e., at frequencies below \SI{31}{Hz}. Furthermore, the sample boundaries would affect the results of both heating geometries, whereas only the measurement with the line-shaped heater shows artifacts at low frequencies. Therefore, we ascribe these artifacts to the finite length of the heater line, which is analyzed in detail in Sec.~\ref{sec:Sec4_3}. To the best of our knowledge, the impact of the heater length has not yet been analyzed in detail for line-heater beam-offset thermoreflectance. Although the line-shaped heater requires such considerations, it simplifies the selection of the fitting ranges owing to the simple exponential decay of the signal. Moreover, it defines the measurement direction unambiguously. Since no heater has to be fabricated on the sample, this direction can be changed simply by rotating the heater line, which is particularly useful for samples with in-plane thermal anisotropy.

\subsection{Silicon nitride membrane}\label{sec:Sec4_2}
\begin{figure*}
    \centering

    \begin{subfigure}[c]{0.325\textwidth}
      \includegraphics[width=\linewidth]{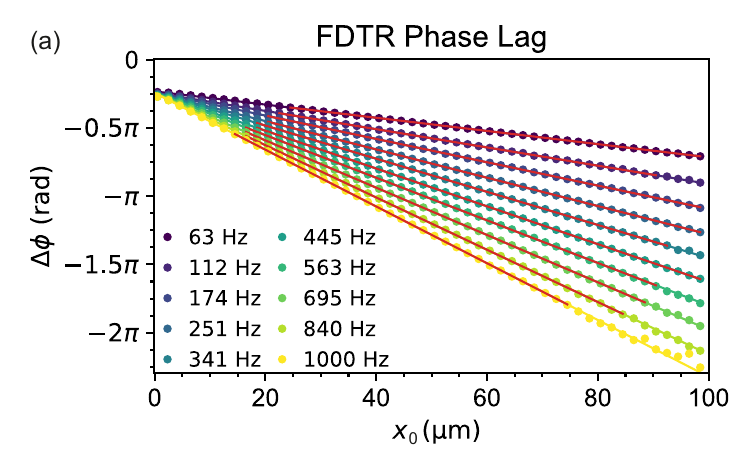}
    \end{subfigure}
    \begin{subfigure}[c]{0.325\textwidth}
      \includegraphics[width=\linewidth]{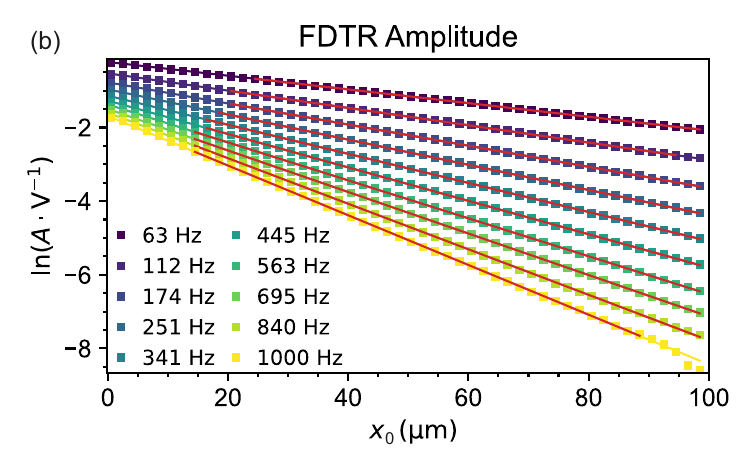}
    \end{subfigure}
    \\ 
    \begin{subfigure}[c]{0.308\textwidth}
      \includegraphics[width=\linewidth]{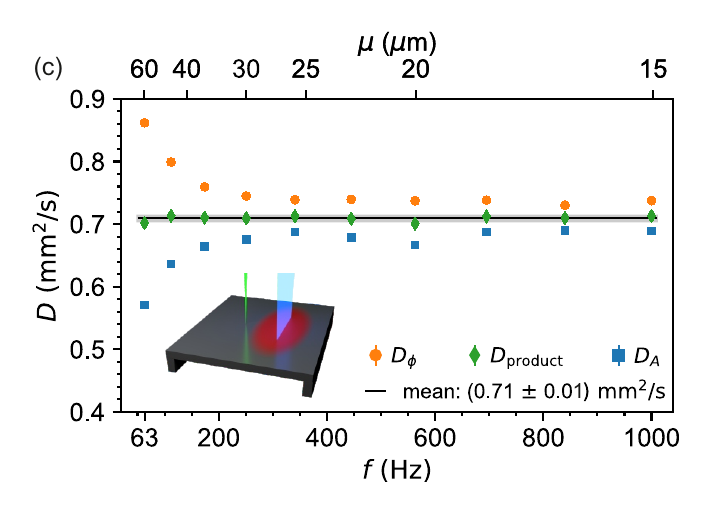}
    \end{subfigure}
    \hspace{0.7cm}
    \begin{subfigure}[c]{0.26\textwidth}
      \includegraphics[width=\linewidth]{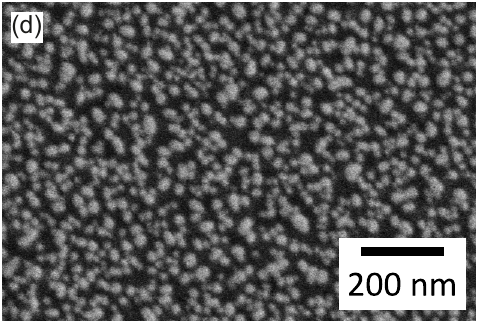}
    \end{subfigure}

    \caption{Beam-offset FDTR results for a \SI{50}{\nano\meter} thick SiN$_\mathrm{x}$ membrane coated with thermally evaporated gold nanoparticles, measured in the line-heater geometry. FDTR phase (a) and amplitude (b), with fits (red lines) according to the exponential decay. (c) Thermal diffusivities extracted from (a) and (b). (d) Scanning electron microscopy image (secondary electron detector) of the gold nanoparticle coating, which acts as a transducer on the transparent SiN$_\mathrm{x}$.}
    \label{fig:Fig3}
\end{figure*}

Optically transparent materials such as SiN$_\mathrm{x}$ pose a challenge for beam-offset thermoreflectance measurements, since the technique requires appreciable optical absorption and a sufficient thermoreflectance response. The usual way to overcome this issue is to coat the sample with a transducer layer made of a metal with a high thermoreflectance coefficient, such as gold. However, especially when the sample is a poor thermal conductor, the transducer contributes substantially to the lateral heat flow, which precludes simple analysis procedures that assume a single-material thermal response. One way to address this issue is to pattern the transducer, e.g., via focused ion beam milling. \cite{Xu.2023} However, this approach is costly and experimentally demanding, and the thermal conductivity within the gold patches remains high. In the present case of a \SI{50}{\nano\meter} thick membrane, the transducer would, therefore, still dominate the thermal response.
To overcome these issues, we use an ultrathin, semitransparent transducer composed of an inherently discontinuous material, which ensures a minimal contribution to the thermal response. For this purpose, we deposited gold with a nominal thickness of \SI{5}{\nano\meter} onto the membrane by thermal evaporation. For such ultrathin gold coatings without an adhesion layer, gold grows in the Volmer--Weber (island) mode and forms discontinuous structures. \cite{Kang.2015} As shown in Fig.~\ref{fig:Fig3}d and Fig.~S2, we obtained an electrically non-percolating layer of roughly spherical gold nanoparticles, which are partially aggregated into small clusters. This nanoparticle coating stained the sample blue and served as a transducer without a continuous path for lateral heat conduction. Moreover, the probe wavelength of \SI{532}{\nano\meter} lies close to the localized surface plasmon resonance of the gold nanoparticles, which enhances both the optical absorption and the thermoreflectance response despite the small amount of deposited gold. In standard FDTR, such a semitransparent transducer would be problematic, since heating and probing are usually assumed to take place exclusively at the sample surface. For a thermally thin sample, however, the temperature is uniform across the thickness, so that the optical penetration depth becomes irrelevant. \cite{Qian.2020,Philipp.2019} \par
Fig.~\ref{fig:Fig3} shows the results of line-heater BO-FDTR measurements on the \SI{50}{\nano\meter} thick SiN$_\mathrm{x}$ membrane coated with the gold nanoparticle transducer. The data were fitted using the 1D heat flow model (Eq.~\ref{eq:Eq2_1_3}). Both the phase and $\ln{A}$ exhibit an almost ideally linear dependence on the offset, as expected for 1D heat flow. We obtained a thermal diffusivity of $D_\mathrm{product} = \SI{0.71}{\milli\meter\squared\per\second}$, which is similar to previously reported values for comparable membranes. \cite{Ftouni.2015} Strikingly, when $\mu > \SI{40}{\micro\meter}$, the $D_\phi$ and $D_A$ diffusivities begin to diverge, as for the Si membrane. Thus, despite the very different diffusivities, the low frequency artifacts occur at the same $\mu$, indicating that they are related to a fixed length in the experiment. To elucidate their origin, we present theoretical considerations on the effect of a finite heater line length $l_\mathrm{pu}$ in the next section.

\subsection{Influence of the heater line length $l_\mathrm{pu}$}\label{sec:Sec4_3}
In this section, we address the deviations observed in the lower frequency region (larger thermal penetration depths) using a line-shaped heater for the Si and SiN$_\mathrm{x}$ membranes shown in Fig.~\ref{fig:Fig2}f and Fig.~\ref{fig:Fig3}c, respectively. We attribute these deviations to the finite length of the heater line, $l_\mathrm{pu}$, which becomes comparable to $\mu$ in this regime. To test this hypothesis, we solved Eq.~\ref{eq:Eq2_4_8} numerically for a glass sample as a function of $l_\mathrm{pu}$. For a single isotropic material, and apart from beam-width effects, the response depends only on the ratios $l_\mathrm{pu}/\mu$ and $x_0/\mu$. The conclusions below therefore also apply to other material systems.

\begin{figure*}
    \centering

    \begin{subfigure}[c]{0.38\textwidth}
      \includegraphics[width=\linewidth]{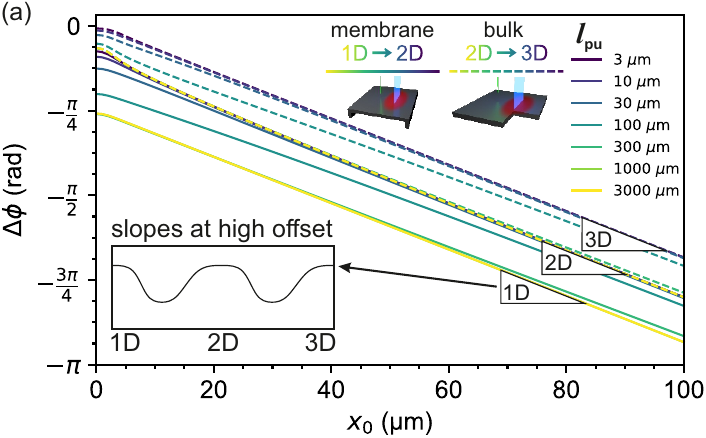}
    \end{subfigure}
    \begin{subfigure}[c]{0.38\textwidth}
      \includegraphics[width=\linewidth]{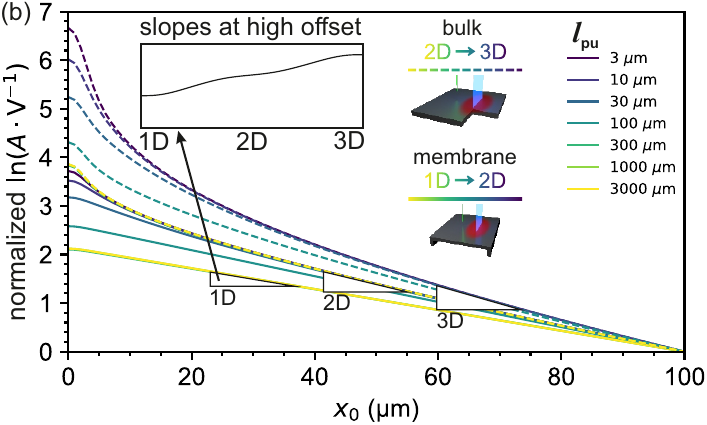}
    \end{subfigure}
    \begin{subfigure}[c]{0.19\textwidth}
      \includegraphics[width=\linewidth]{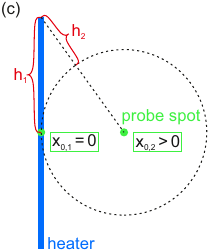}
    \end{subfigure}

    \caption{Calculated influence of the heater line length $l_\mathrm{pu}$ on the BO-FDTR phase (a) and amplitude (b) at \SI{63}{\Hz} ($\mu = \SI{47}{\micro\meter}$) for a sample with the thermal properties of glass. Solid lines correspond to a thermally thin sample, dashed lines to a thermally thick sample. $\ln{A}$ is normalized to 0 at $x_0 = \SI{100}{\micro\meter}$ to facilitate the comparison of the amplitude trends. The insets sketch how the slopes at large offsets evolve with the heat flow dimensionality. (c) Schematic of the measurement geometry illustrating why larger offsets are more sensitive to effects of the finite line length.}
    \label{fig:Fig4}
\end{figure*}

We considered two limiting geometries and calculated the respective phase and amplitude at $f = \SI{63}{\Hz}$, corresponding to $\mu = \SI{47}{\micro\meter}$ (Fig.~\ref{fig:Fig4}a and Fig.~\ref{fig:Fig4}b): (i) a bulk sample, for which an infinitely long heater line ($l_\mathrm{pu} \rightarrow \infty$) produces 2D heat flow, and (ii) a \SI{100}{\nano\meter} suspended film, for which the same limit produces 1D heat flow. We modeled the suspended film by placing a very large thermal boundary resistance (almost infinite in practice) of \SI{1e10}{\meter\squared\kelvin\per\watt} beneath it, which suppresses any significant heat flow into the underlying material. To make the offset trends in Fig.~\ref{fig:Fig4}b easier to compare, $\ln{A}$ is normalized to zero at $x_0 = \SI{100}{\micro\meter}$.
For $l_\mathrm{pu} \geq \SI{1000}{\micro\meter}$ ($l_\mathrm{pu}/\mu \gtrsim 20$), the results for the suspended film converge exactly to the expected 1D limit. However, as $l_\mathrm{pu}$ decreases, the ends of the heater line enter the region probed by the thermal wave, and the offset trends become distorted. At very short $l_\mathrm{pu}$, the heater effectively behaves like a point source, resulting in 2D heat flow in the suspended film. The obtained phase and amplitude trends coincide with the case of a long line heater ($l_\mathrm{pu} \rightarrow \infty$) on a bulk sample, since that is also a 2D heat flow geometry. When $l_\mathrm{pu}$ is decreased on the bulk sample, the same transition as for the suspended film occurs, but from 2D to 3D heat flow.
The phase distortions in Fig.~\ref{fig:Fig4}a appear first at large offsets. The reason is geometric (Fig.~\ref{fig:Fig4}c): the effective distance $h_2$, i.e., how much farther the line ends are from the probe than the nearest point of the line, decreases with increasing $x_0$. The finite nature of the line therefore has more effect at large offsets. Intuitively, an observer close to a finite line sees an extended, 1D object, whereas a distant observer sees an almost point-like source that covers only a small fraction of the field of view. \par

Because large offsets are affected first, the phase slopes flatten during the transition. The amplitude trends, in contrast, steepen, because shortening the heater line increases the dimensionality of the heat flow (see Sec.~\ref{sec:Sec2}). For the suspended film, the amplitude changes from $|\tilde{T}| \propto \exp(-x/\mu)$ (1D) to $|\tilde{T}| \propto \exp(-x/\mu)/\sqrt{x}$ (2D). For the bulk sample, it changes from 2D to $|\tilde{T}| \propto \exp(-x/\mu)/x$ (3D). Once the heat flow reaches the higher-dimensional limit, the phase at large offsets again follows the expected dependence $\phi \propto -x/\mu$. Within the offset range considered here, the finite line length affects the phase for $l_\mathrm{pu}/\mu \lesssim 10$, whereas it strongly affects the amplitude only for $l_\mathrm{pu}/\mu \lesssim 4$. For $l_\mathrm{pu} = \SI{400}{\micro\meter}$, these thresholds correspond to $\mu \gtrsim \SI{40}{\micro\meter}$ and $\mu \gtrsim \SI{100}{\micro\meter}$, respectively. This agrees with the onset of the deviations observed experimentally (Secs.~\ref{sec:Sec4_1} and \ref{sec:Sec4_2}). These thresholds depend on the offset range, however: extending the measurement to larger offsets reduces $h_2$ and shifts the onset of finite-length effects to larger values of $l_\mathrm{pu}/\mu$.
Remarkably, the dimensionality transition is nearly unchanged when a \SI{45}{\nano\meter} thick gold transducer is added on top of the bulk glass sample (Fig.~S5). Even though gold has a much higher thermal diffusivity, the transition is governed by the thermal penetration depth in the substrate. This indicates that thin films on a substrate have little influence on the finite-length effect. Finally, Fig.~\ref{fig:Fig4}b highlights a key advantage of the line heater in BO-FDTR: because the heat flow has lower dimensionality, the amplitude decays much more slowly with offset than for a point-like heater. As a result, measurements at large offsets are possible with good signal quality and without excessive heating of the sample.

\subsection{Bulk glass}\label{sec:Sec4_4}
Finally, we consider a bulk glass substrate coated with a \SI{45}{\nano\meter} thick Au transducer. This two-layer geometry is the standard sample configuration in thermoreflectance experiments, where a thin metal film provides a strong and well-defined thermoreflectance signal. For BO-FDTR, however, it is also a particularly demanding case, since the thermal conductivities of the two layers differ by more than two orders of magnitude ($k_\mathrm{glass} \approx \SI{1}{\watt\per\meter\per\kelvin}$ versus $k_\mathrm{Au} \approx \SI{200}{\watt\per\meter\per\kelvin}$). The highly conductive transducer spreads the heat laterally, so the offset dependence of the signal is determined by both layers and not by the substrate alone. The question is, therefore, to what extent BO-FDTR can still determine the thermal conductivity of a low-conductivity substrate beneath a highly conductive transducer.

\begin{figure*}
    \centering

    \begin{subfigure}{0.325\textwidth}
      \includegraphics[width=\linewidth]{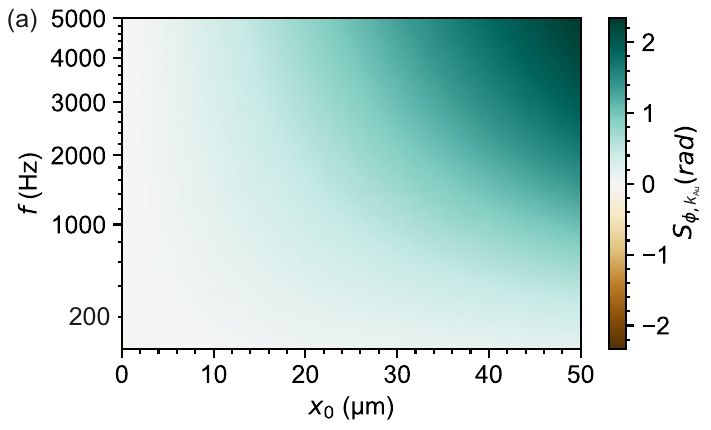}
    \end{subfigure}
    \begin{subfigure}{0.325\textwidth}
      \includegraphics[width=\linewidth]{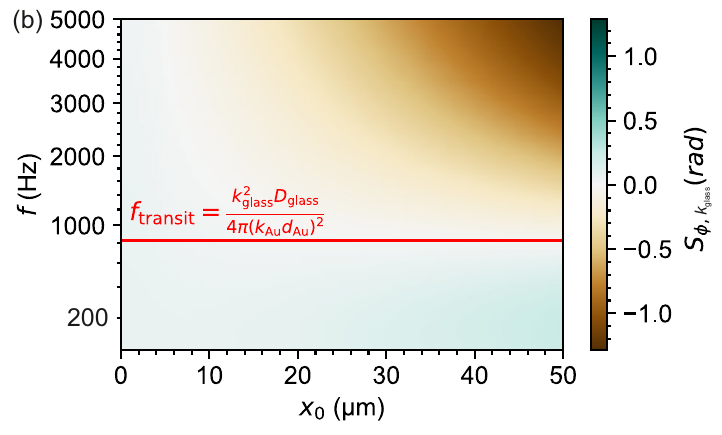}
    \end{subfigure}
    \begin{subfigure}{0.33\textwidth}
      \includegraphics[width=\linewidth]{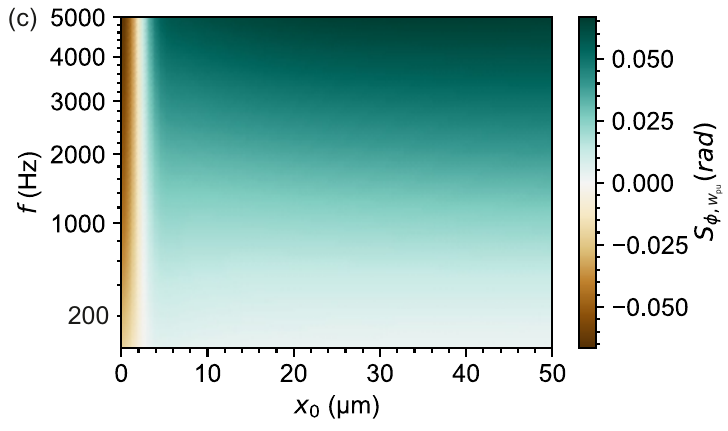}
    \end{subfigure}

    \vspace{0.5em}

    \begin{subfigure}{0.32\textwidth}
      \includegraphics[width=\linewidth]{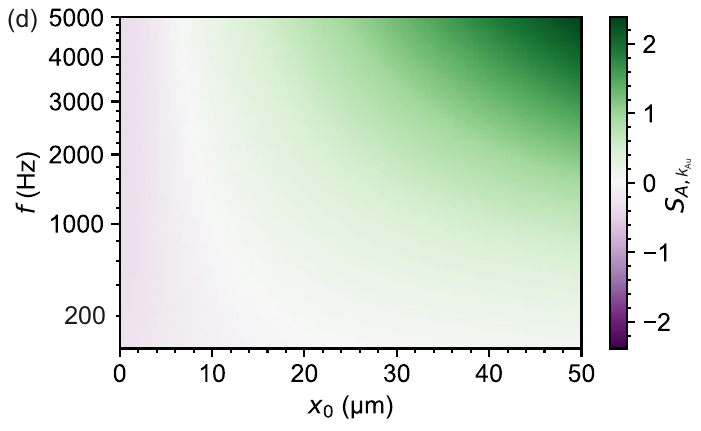}
    \end{subfigure}
    \begin{subfigure}{0.33\textwidth}
      \includegraphics[width=\linewidth]{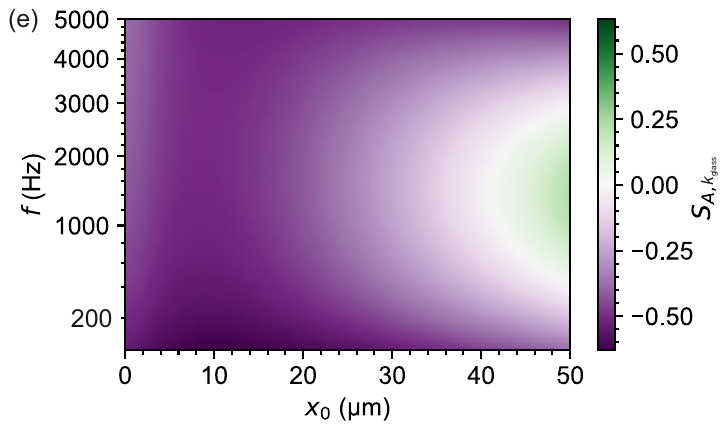}
    \end{subfigure}
    \begin{subfigure}{0.33\textwidth}
      \includegraphics[width=\linewidth]{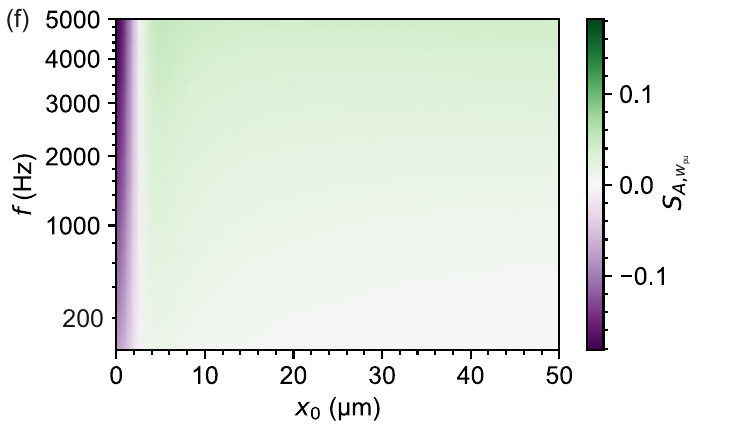}
    \end{subfigure}

    \caption{Sensitivities of the two-layer model for a glass sample with a \SI{45}{\nano\meter} thick gold transducer to the parameters $k_\mathrm{Au}$, $k_\mathrm{glass}$, and $w_\mathrm{pu}$. (a)--(c) Phase and (d)--(f) amplitude sensitivities according to Eq.~\ref{eq:Eq4_4_1}.}
    \label{fig:Fig5}
\end{figure*}

To assess the feasibility of extracting thermal properties from BO-FDTR measurements on such a two-layer sample, we calculated parameter sensitivities from the temperature response $\tilde{T}(f, x_0)$ given by Eq.~\ref{eq:Eq2_4_8}. We used the definition of the phase sensitivity $S_\phi$ common in the FDTR literature \cite{Schmidt.2009} and extended it to the amplitude sensitivity $S_A$, which is rarely considered in FDTR experiments:
\begin{equation}
    S_\phi (u) = \frac{\partial \phi}{\partial \ln{u}} ; \qquad S_A (u) = \frac{\partial \ln{A}}{\partial \ln{u}}
    \label{eq:Eq4_4_1}
\end{equation}
where $u$ is the model parameter of interest. The derivatives were evaluated by central finite differences, multiplying $u$ by $e^{\pm 0.01}$, e.g., $S_\phi \approx [\phi(e^{0.01}u) - \phi(e^{-0.01}u)]/0.02$. Figure~\ref{fig:Fig5} shows the sensitivities to the most relevant model parameters. Since the fits allow a constant shift of $\phi$ and $\ln{A}$ at each frequency (see Sec.~\ref{sec:Sec3_3}), any offset-independent part of the sensitivity is absorbed by this shift. The information that is useful for fitting is, therefore, contained in the offset dependence of the sensitivities, $\partial S / \partial x_0$, and in how this dependence changes with frequency, rather than in their absolute values. As expected, the signal is highly sensitive to the thermal conductivity of the transducer, $k_\mathrm{Au}$. The offset and frequency dependence of the corresponding sensitivities largely follows the behavior expected from the thermal penetration depth: increasing $k_\mathrm{Au}$ flattens the offset slopes, similar to increasing the diffusivity in a single-layer sample. \par

For all sample parameters except $k_\mathrm{glass}$, $S_\phi$ and $S_A$ follow similar trends. The sensitivities to $k_\mathrm{glass}$ (Figs.~\ref{fig:Fig5}b and \ref{fig:Fig5}e), in contrast, show distinct features. Most notably, a transition occurs at $f \approx \SI{800}{\Hz}$, where $\partial S_\phi / \partial x_0$ changes sign. As shown in Sec.~S4, this transition consistently takes place at the frequency $f_\mathrm{transit}$ where $k_\mathrm{Au} \cdot d_\mathrm{Au} = 0.5 \cdot k_\mathrm{glass} \cdot \mu_\mathrm{glass}$, i.e., at the crossover between glass-dominated (at low frequencies) and gold-dominated (at high frequencies) lateral thermal conductance. In the amplitude, this manifests as an extremum of $\partial S_A / \partial x_0$ at slightly higher frequencies.
These features lie well within the experimentally accessible ranges of offset and frequency. Because they have no counterpart in the sensitivities of other parameters, they allow $k_\mathrm{glass}$ to be separated from the remaining parameters of the two-layer model. \par

At offsets $x_0 \lesssim 2(w_\mathrm{pr} + w_\mathrm{pu})$, the signal is markedly sensitive to the beam radii (Figs.~\ref{fig:Fig5}c and \ref{fig:Fig5}f). This agrees with the established finding that precise beam alignment and accurate knowledge of the beam radii are crucial in standard FDTR, where pump and probe are coaxial. \cite{Schmidt.2009,Kirsch.2024} Beyond the beam-overlap region, the influence of the beam radii reduces approximately to a constant at each frequency. Therefore, it can be eliminated in the same way as for the membrane measurements: by excluding small beam offsets from the analysis and allowing a constant shift of the data at each frequency. Sensitivities to further model parameters are shown in Fig.~S4 of the Supplementary Information. The sensitivities to the volumetric heat capacity of the glass follow trends similar to those of $k_\mathrm{Au}$, so these two parameters are expected to be correlated in a fit, and one of them should be fixed independently. The heater line length becomes relevant below $f \approx \SI{100}{\Hz}$, i.e., for $\mu_\mathrm{glass} \gtrsim \SI{40}{\micro\meter}$ or, equivalently, $l_\mathrm{pu}/\mu_\mathrm{glass} \lesssim 10$, in agreement with the criterion derived in Sec.~\ref{sec:Sec4_3}.

\begin{figure*}
    \centering

    \begin{subfigure}{0.48\textwidth}
      \includegraphics[width=\linewidth]{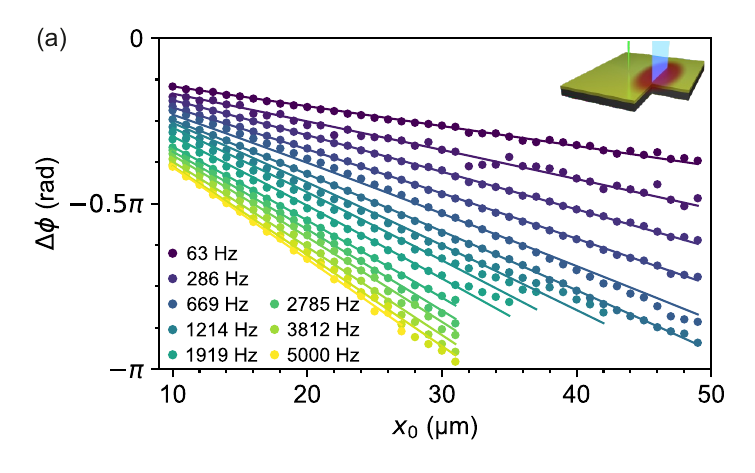}
    \end{subfigure}
    \begin{subfigure}{0.48\textwidth}
      \includegraphics[width=\linewidth]{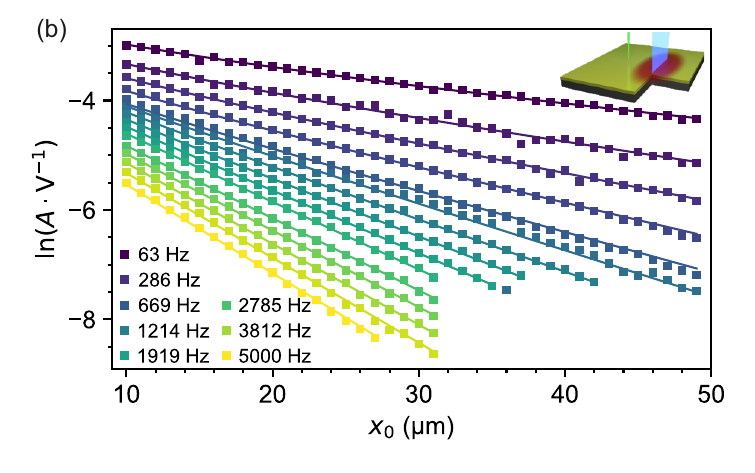}
    \end{subfigure}

 \caption{Line-heater BO-FDTR measurements on Au-coated soda-lime glass. Measured phase (a) and amplitude (b) versus offset for frequencies between \SI{63}{\Hz} and \SI{5}{\kilo\Hz} (symbols), with a global fit of the two-layer model (Eq.~\ref{eq:Eq2_4_8}; lines) in which $k_\mathrm{Au} = \SI{124}{\watt\per\meter\per\kelvin}$ and $k_\mathrm{glass} = \SI{0.87}{\watt\per\meter\per\kelvin}$ are the fit parameter results.}
 
    \label{fig:Fig6}
\end{figure*}

Based on the sensitivity analysis, we fitted the measured phase and amplitude simultaneously at all frequencies using the two-layer model of Eq.~\ref{eq:Eq2_4_8}, with $k_\mathrm{glass}$ and $k_\mathrm{Au}$ as the only free thermal parameters. Because the heat capacity of the glass is correlated with $k_\mathrm{Au}$ (Sec.~\ref{sec:Sec4_4}, Fig.~S4), it was fixed to its literature value, together with the heat capacity and thickness of the Au film. As for the membranes, the influence of the beam radii was eliminated by excluding offsets $x_0 \lesssim 2(w_\mathrm{pr} + w_\mathrm{pu})$ ($< \SI{10}{\micro\meter}$ in the present case) and by allowing a constant shift of $\phi$ and $\ln{A}$ at each frequency. The finite heater length $l_\mathrm{pu}$ is included explicitly in the model, so the frequencies below \SI{100}{\Hz} did not need to be excluded. Figure~\ref{fig:Fig6} shows that the model reproduces both the phase and the amplitude over the full frequency range of 63--5000~\si{\Hz} and offset range of 10--50~\si{\micro\meter}. The fit yields $k_\mathrm{glass} = 0.87 \pm 0.01$~\si{\watt\per\meter\per\kelvin} and $k_\mathrm{Au} = 124 \pm 1$~\si{\watt\per\meter\per\kelvin}, with errors indicating the fit-derived $1\sigma$ uncertainties. The value for the glass agrees with the literature value for soda-lime glass of \SI{0.937}{\watt\per\meter\per\kelvin} \cite{Cardarelli.2000} to within $< \SI{10}{\%}$. The conductivity of the Au film lies below that of bulk gold (\SI{317}{\watt\per\meter\per\kelvin}), as expected for a \SI{45}{\nano\meter} thick film owing to boundary and grain-boundary scattering of electrons. These results demonstrate that BO-FDTR with a line-shaped heater can determine the in-plane thermal conductivity of a thermal insulator beneath a highly conductive metal transducer, even though the lateral heat spreading in the transducer exceeds that in the substrate at high frequencies (low penetration depth).

\section{Conclusions}\label{sec:Sec5}
In this work, we have extended the analysis of beam-offset frequency-domain thermoreflectance (BO-FDTR) with a line-shaped heater in three respects, without increasing the experimental complexity with respect to standard FDTR. First, point- and line-shaped heaters on the same \SI{2}{\micro\meter} thick Si membrane, which give rise to 2D and 1D heat flow, respectively, yield diffusivities that agree to within \SI{5}{\%}. Within each geometry, the independent extraction of the diffusivity from the amplitude and from the phase provides an internal validation, and their combination in the ``product method'' compensates for heat losses. For optically transparent thin films, an ultrathin, non-percolating gold nanoparticle transducer preserves the single-material analysis, as demonstrated for a \SI{50}{\nano\meter} thick SiN$_\mathrm{x}$ membrane.

Second, we established the minimum heater line length required to avoid deviations from the ideal response. Within the offset range employed here, the phase and amplitude remain undistorted for $l_\mathrm{pu} \gtrsim 10\,\mu$, and for $l_\mathrm{pu} \gtrsim 4\,\mu$, the amplitude slope increases strongly. For our \SI{400}{\micro\meter} long line, these thresholds ($\mu \approx \SI{40}{\micro\meter}$ and \SI{100}{\micro\meter}) quantitatively explain the low-frequency deviations observed on both membranes. Since the criterion depends only on $l_\mathrm{pu}/\mu$, it applies to other materials and even to a transducer-coated glass substrate, with $\mu$ referring to the glass. Equivalently, it sets a lower bound on the modulation frequency, $f_\mathrm{min} \approx 100\,D/(\pi l_\mathrm{pu}^2)$.

Third, a multilayer Green's function analysis that includes the finite line length and is insensitive to the beam widths enables the simultaneous determination of the thermal conductivities of a gold transducer and a glass substrate, owing to distinct sensitivity features at large offsets. From a metrology point of view, this sample geometry is particularly interesting due to the widespread use of glass substrates and gold transducer coatings in thermoreflectance measurements. We identified a change between regimes of glass- and gold-dominated lateral heat flow at a crossover frequency $f_\mathrm{transit} = \tfrac{k_\mathrm{glass}^2 D_\mathrm{glass}}{4 \pi (k_\mathrm{Au}d_\mathrm{Au})^2}$. This empirical relation provides a practical criterion for predicting which sample component dominates the lateral heat flow under a given measurement condition. An analytical derivation in future work could further establish the physical basis of the crossover.

None of the presented analysis approaches requires precise knowledge of the beam widths, and all of them extend naturally to anisotropic samples by rotating the heater line. BO-FDTR with large offsets is, therefore, a robust, low-calibration route to directional thermal transport. The line length criterion is also relevant to other periodic heating techniques that use line-shaped heaters, such as lock-in infrared thermography and the $3\omega$ method.

\section*{Acknowledgements}
S.F. gratefully acknowledges the support of the Elite Network of Bavaria (ENB) and the University of Bayreuth graduate school. Help from Keylab Electron Microscopy in conducting SEM measurements is appreciated. The authors thank Stefan Rettinger and Viktoria Veitengruber for their support for visualizations and nanoparticle characterization. This work has been supported by the Collaborative Research Center 1585 MultiTrans, Project C01 of the German Research Foundation (Grant number 492723217). We also acknowledge financial support by MCIN/AEI/10.13039/501100011033 under grant PID2024-162811NB-I00, and the Severo Ochoa Centres of Excellence Program under grant CEX2023-001263-S. The authors thank the European Commission for funding through the Marie Skłodowska-Curie grant agreement  number 101226517 (FADOS). During the preparation of this manuscript, the authors used Microsoft Copilot to assist with language refinement and grammar correction. The authors critically reviewed and edited the generated suggestions and assume full responsibility for the content of the publication.

\printcredits

\section*{Data Availability}
The data that support the findings of this study are available from the corresponding author upon reasonable request.

\section*{Conflict of interest}
The authors declare no conflict of interest.

\bibliographystyle{model1-num-names}

\bibliography{refs}

@book{Abramowitz.1965,
 year = {1965},
 title = {Handbook of mathematical functions with formulas, graphs, and mathematical tables},
 address = {New York, NY},
 edition = {9. Dover print.; [Nachdr. der Ausg. von 1972]},
 publisher = {{Dover Publications}},
 isbn = {0486612724},
 series = {Dover books on mathematics},
 editor = {Abramowitz, Milton and Stegun, Irene A.}
}

@article{Jacquot.2002,
 author = {Jacquot, A. and Lenoir, B. and Dauscher, A. and St{\"o}lzer, M. and Meusel, J.},
 year = {2002},
 title = {Numerical simulation of the 3w method for measuring the thermal conductivity},
 pages = {4733--4738},
 volume = {91},
 number = {7},
 journal = {J. Appl. Phys.},
 doi = {10.1063/1.1459611}
}

@article{Kang.2015,
 author = {Kang, Minhee and Park, Sang-Gil and Jeong, Ki-Hun},
 year = {2015},
 title = {Repeated Solid-state Dewetting of Thin Gold Films for Nanogap-rich Plasmonic Nanoislands},
 pages = {14790},
 volume = {5},
 journal = {Scientific reports},
 doi = {10.1038/srep14790}
}

@article{OrdonezMiranda.2023,
 author = {Ordonez-Miranda, Jose and Jalabert, Laurent and Wu, Yunhui and Volz, Sebastian and Nomura, Masahiro},
 year = {2023},
 title = {Analytical integration of the heater and sensor 3w signals of anisotropic bulk materials and thin films},
 pages = {205104},
 volume = {133},
 number = {20},
 journal = {J. Appl. Phys.},
 doi = {10.1063/5.0151725}
}

@article{Paoloni.2002b,
 author = {Paoloni, S. and Fournier, D.},
 year = {2002},
 title = {Semi-empirical approach for the analysis of infrared photothermal microscopy},
 pages = {5955--5958},
 volume = {92},
 number = {10},
 journal = {J. Appl. Phys.},
 doi = {10.1063/1.1511296}
}

@article{Pradere.2006,
 author = {Prad{\`e}re, C. and Goyh{\'e}n{\`e}che, J. M. and Batsale, J. C. and Dilhaire, S. and Pailler, R.},
 year = {2006},
 title = {Thermal diffusivity measurements on a single fiber with microscale diameter at very high temperature},
 pages = {443--451},
 volume = {45},
 number = {5},
 journal = {Int. J. Therm. Sci.},
 doi = {10.1016/j.ijthermalsci.2005.05.010}
}

@article{Ramu.2012,
 author = {Ramu, Ashok T. and Bowers, John E.},
 year = {2012},
 title = {A {\textquotedbl}2-omega{\textquotedbl} technique for measuring anisotropy of thermal conductivity},
 pages = {124903},
 volume = {83},
 number = {12},
 journal = {Rev. Sci. Instrum.},
 doi = {10.1063/1.4770131}
}

@article{Shi.2003,
 author = {Shi, Li and Li, Deyu and Yu, Choongho and Jang, Wanyoung and Kim, Dohyung and Yao, Zhen and Kim, Philip and Majumdar, Arunava},
 year = {2003},
 title = {Measuring Thermal and Thermoelectric Properties of One-Dimensional Nanostructures Using a Microfabricated Device},
 pages = {881--888},
 volume = {125},
 number = {5},
 journal = {Journal of Heat Transfer},
 doi = {10.1115/1.1597619}
}

@article{Tang.2021,
 author = {Tang, Lei and Dames, Chris},
 year = {2021},
 title = {Anisotropic thermal conductivity tensor measurements using beam-offset frequency domain thermoreflectance (BO-FDTR) for materials lacking in-plane symmetry},
 pages = {120600},
 volume = {164},
 journal = {Int. J. Heat Mass Transf.},
 doi = {10.1016/j.ijheatmasstransfer.2020.120600}
}

@book{Touloukian.1979,
 year = {1979},
 title = {Thermophysical properties of matter},
 address = {New York},
 publisher = {IFI/Plenum},
 isbn = {0306670208},
 editor = {Touloukian, Yeram S.}
}

@article{Xu.2024,
 author = {Xu, Kai and Armesto, Luis Mart{\'i}nez and Sv{\v{e}}tl{\'i}k, Josef and Sierra, Juan F. and Marinova, Vera and Dimitrov, Dimitre and Go{\~n}i, Alejandro R. and Krysztofik, Adam and Graczykowski, Bartlomiej and Rurali, Riccardo and Valenzuela, Sergio O. and Reparaz, Juan Sebasti{\'a}n},
 year = {2024},
 title = {Unravelling the origin of thermal anisotropy in {PdSe}2},
 pages = {045006},
 volume = {11},
 number = {4},
 journal = {2D Materials},
 doi = {10.1088/2053-1583/ad64e3}
}

@article{Rahman.2018,
 author = {Rahman, Mizanur and Shahzadeh, Mohammadreza and Braeuninger-Weimer, Philipp and Hofmann, Stephan and Hellwig, Olav and Pisana, Simone},
 year = {2018},
 title = {Measuring the thermal properties of anisotropic materials using beam-offset frequency domain thermoreflectance},
 pages = {245110},
 volume = {123},
 number = {24},
 journal = {J. Appl. Phys.},
 doi = {10.1063/1.5033966}
}

@article{Ftouni.2015,
 author = {Ftouni, Hossein and Blanc, Christophe and Tainoff, Dimitri and Fefferman, Andrew D. and Defoort, Martial and Lulla, Kunal J. and Richard, Jacques and Collin, Eddy and Bourgeois, Olivier},
 year = {2015},
 title = {Thermal conductivity of silicon nitride membranes is not sensitive to stress},
 pages = {125439},
 volume = {92},
 number = {12},
 journal = {Phys. Rev. B},
 doi = {10.1103/PhysRevB.92.125439}
}

@article{Dames.2013,
 author = {Dames, Chris},
 year = {2013},
 title = {MEASURING THE THERMAL CONDUCTIVITY OF THIN FILMS: 3 OMEGA AND RELATED ELECTROTHERMAL METHODS},
 pages = {7--49},
 volume = {16},
 number = {1},
 journal = {Annu. Rev. Heat Transf.},
 doi = {10.1615/AnnualRevHeatTransfer.v16.20}
}

@article{Fabbri.1995,
 author = {Fabbri, L. and Fenici, P.},
 year = {1995},
 title = {Three-dimensional photothermal radiometry for the determination of the thermal diffusivity of solids},
 pages = {3593--3600},
 volume = {66},
 number = {6},
 journal = {Rev. Sci. Instrum.},
 doi = {10.1063/1.1146443}
}

@article{BorcaTasciuc.2001,
 author = {Borca-Tasciuc, T. and Kumar, A. R. and Chen, G.},
 year = {2001},
 title = {Data reduction in 3w method for thin-film thermal conductivity determination},
 pages = {2139--2147},
 volume = {72},
 number = {4},
 journal = {Review of Scientific Instruments},
 doi = {10.1063/1.1353189}
}

@article{Bedoya.2024,
 author = {Bedoya, A. and Salazar, A. and Mendioroz, A. and Mar{\'i}n, E.},
 year = {2024},
 title = {Measuring the in-plane thermal diffusivity of anisotropic solids by lock-in infrared thermography: Laser-spot vs laser-line heating},
 pages = {135102},
 volume = {135},
 number = {13},
 journal = {J. Appl. Phys.},
 doi = {10.1063/5.0198882}
}

@article{Fournier.2020,
 author = {Fournier, D. and Marangolo, M. and Fretigny, C.},
 year = {2020},
 title = {Measurement of thermal properties of bulk materials and thin films by modulated thermoreflectance (MTR)},
 volume = {128},
 number = {24},
 journal = {Journal of Applied Physics},
 doi = {10.1063/5.0019025}
}

@article{Feser.2012,
 author = {Feser, Joseph P. and Cahill, David G.},
 year = {2012},
 title = {Probing anisotropic heat transport using time-domain thermoreflectance with offset laser spots},
 pages = {104901},
 volume = {83},
 number = {10},
 journal = {Rev. Sci. Instrum.},
 doi = {10.1063/1.4757863}
}

@article{Feser.2014,
 author = {Feser, Joseph P. and Liu, Jun and Cahill, David G.},
 year = {2014},
 title = {Pump-probe measurements of the thermal conductivity tensor for materials lacking in-plane symmetry},
 pages = {104903},
 volume = {85},
 number = {10},
 journal = {Rev. Sci. Instrum.},
 doi = {10.1063/1.4897622}
}

@article{Akura.2025,
 author = {Akura, Yuki and Ikeda, Yasuaki and Matsunaga, Yuki and Shimofuri, Masaki and Banerjee, Amit and Tsuchiya, Toshiyuki and Hirotani, Jun},
 year = {2025},
 title = {Frequency-domain thermoreflectance with beam offset without the spot distortion for accurate thermal conductivity measurement of anisotropic materials},
 pages = {014902},
 volume = {96},
 number = {1},
 journal = {Rev. Sci. Instrum.},
 doi = {10.1063/5.0237004}
}

@article{Fournier.2018,
 author = {Fournier, D. and Marangolo, M. and Eddrief, M. and Kolesnikov, N. N. and Fretigny, C.},
 year = {2018},
 title = {Straightforward measurement of anisotropic thermal properties of a {Bi}2{Se}3 single crystal},
 pages = {115701},
 volume = {30},
 number = {11},
 journal = {Journal of physics. Condensed matter : an Institute of Physics journal},
 doi = {10.1088/1361-648X/aaad3c}
}

@article{Bisson.1998,
 author = {Bisson, J. F. and Fournier, D.},
 year = {1998},
 title = {Influence of diffraction on low thermal diffusivity measurements with infrared photothermal microscopy},
 pages = {1036--1042},
 volume = {83},
 number = {2},
 journal = {J. Appl. Phys.},
 doi = {10.1063/1.366794}
}

@article{Cahill.1990,
 author = {Cahill, David G.},
 year = {1990},
 title = {Thermal conductivity measurement from 30 to 750 K: the 3w method},
 pages = {802--808},
 volume = {61},
 number = {2},
 journal = {Rev. Sci. Instrum.},
 doi = {10.1063/1.1141498}
}

@book{Cardarelli.2000,
 author = {Cardarelli, Fran{\c{c}}ois},
 year = {2000},
 title = {Materials Handbook: A Concise Desktop Reference},
 address = {London},
 publisher = {{Springer London}},
 isbn = {978-1-4471-3650-7}
}

@book{Carslaw.2008,
 author = {Carslaw, Horatio S. and Jaeger, J. C.},
 year = {2008},
 title = {Conduction of Heat in Solids},
 address = {Oxford},
 edition = {2. ed.},
 publisher = {{Clarendon Press}},
 isbn = {0198533683},
 series = {Oxford science publications}
}

@article{ChavezAngel.2014,
 author = {Ch{\'a}vez-{\'A}ngel, E. and Reparaz, J. S. and Gomis-Bresco, J. and Wagner, M. R. and Cuffe, J. and Graczykowski, B. and Shchepetov, A. and Jiang, H. and Prunnila, M. and Ahopelto, J. and Alzina, F. and {Sotomayor Torres}, C. M.},
 year = {2014},
 title = {Reduction of the thermal conductivity in free-standing silicon nano-membranes investigated by non-invasive Raman thermometry},
 pages = {012113},
 volume = {2},
 number = {1},
 journal = {APL Mater.},
 doi = {10.1063/1.4861796}
}

@article{Feldman.1999,
 author = {Feldman, Albert},
 year = {1999},
 title = {Algorithm for solutions of the thermal diffusion equation in a stratified medium with a modulated heating source},
 pages = {293--298},
 volume = {31},
 number = {31},
 journal = {High Temp. - High Press.}
}

@article{Ishizaki.2019,
 author = {Ishizaki, T. and Nagano, H.},
 year = {2019},
 title = {Measurement of 3D thermal diffusivity distribution with lock-in thermography and application for high thermal conductivity CFRPs},
 pages = {248--256},
 volume = {99},
 journal = {Infrared Phys. Technol.},
 doi = {10.1016/j.infrared.2019.04.023}
}

@article{Jiang.2018b,
 author = {Jiang, Puqing and Qian, Xin and Yang, Ronggui},
 year = {2018},
 title = {A new elliptical-beam method based on time-domain thermoreflectance (TDTR) to measure the in-plane anisotropic thermal conductivity and its comparison with the beam-offset method},
 pages = {094902},
 volume = {89},
 number = {9},
 journal = {Rev. Sci. Instrum.},
 doi = {10.1063/1.5029971}
}

@article{Kirsch.2024,
 author = {Kirsch, Dylan J. and Martin, Joshua and Warzoha, Ronald and McLean, Mark and Windover, Donald and Takeuchi, Ichiro},
 year = {2024},
 title = {An instrumentation guide to measuring thermal conductivity using frequency domain thermoreflectance (FDTR)},
 pages = {103006},
 volume = {95},
 number = {10},
 journal = {Rev. Sci. Instrum.},
 doi = {10.1063/5.0213738}
}

@article{Mendioroz.2009,
 author = {Mendioroz, Arantza and Fuente-Dacal, Raquel and Api{\~n}aniz, Estibaliz and Salazar, Agust{\'i}n},
 year = {2009},
 title = {Thermal diffusivity measurements of thin plates and filaments using lock-in thermography},
 pages = {074904},
 volume = {80},
 number = {7},
 journal = {Rev. Sci. Instrum.},
 doi = {10.1063/1.3176467}
}

@article{Paoloni.2002,
 author = {Paoloni, S. and Fournier, D.},
 year = {2002},
 title = {Spectral dependence of signal distortions in spatially resolved photothermal radiometry},
 pages = {5950--5954},
 volume = {92},
 number = {10},
 journal = {J. Appl. Phys.},
 doi = {10.1063/1.1511295}
}

@article{Perez.2022,
 author = {P{\'e}rez, Luis A. and Xu, Kai and Wagner, Markus R. and D{\"o}rling, Bernhard and Perevedentsev, Aleksandr and Go{\~n}i, Alejandro R. and Campoy-Quiles, Mariano and Alonso, M. Isabel and Reparaz, Juan Sebasti{\'a}n},
 year = {2022},
 title = {Anisotropic thermoreflectance thermometry: A contactless frequency-domain thermoreflectance approach to study anisotropic thermal transport},
 pages = {034902},
 volume = {93},
 number = {3},
 journal = {Rev. Sci. Instrum.},
 doi = {10.1063/5.0066166}
}

@article{Philipp.2019,
 author = {Philipp, Alexandra and Pech-May, Nelson W. and Kopera, Bernd A. F. and Lechner, Anna M. and Rosenfeldt, Sabine and Retsch, Markus},
 year = {2019},
 title = {Direct Measurement of the In-Plane Thermal Diffusivity of Semitransparent Thin Films by Lock-In Thermography: An Extension of the Slopes Method},
 pages = {8476--8483},
 volume = {91},
 number = {13},
 journal = {Anal. Chem.},
 doi = {10.1021/acs.analchem.9b01583}
}

@article{Qian.2020,
 author = {Qian, Xin and Ding, Zhiwei and Shin, Jungwoo and Schmidt, Aaron J. and Chen, Gang},
 year = {2020},
 title = {Accurate measurement of in-plane thermal conductivity of layered materials without metal film transducer using frequency domain thermoreflectance},
 pages = {064903},
 volume = {91},
 number = {6},
 journal = {Rev. Sci. Instrum.},
 doi = {10.1063/5.0003770}
}

@article{Rodin.2017,
 author = {Rodin, David and Yee, Shannon K.},
 year = {2017},
 title = {Simultaneous measurement of in-plane and through-plane thermal conductivity using beam-offset frequency domain thermoreflectance},
 pages = {014902},
 volume = {88},
 number = {1},
 journal = {Rev. Sci. Instrum.},
 doi = {10.1063/1.4973297}
}

@article{Schmidt.2009,
 author = {Schmidt, Aaron J. and Cheaito, Ramez and Chiesa, Matteo},
 year = {2009},
 title = {A frequency-domain thermoreflectance method for the characterization of thermal properties},
 pages = {094901},
 volume = {80},
 number = {9},
 journal = {Rev. Sci. Instrum.},
 doi = {10.1063/1.3212673}
}

@article{Wolf.2004,
 author = {Wolf, A. and Pohl, P. and Brendel, R.},
 year = {2004},
 title = {Thermophysical analysis of thin films by lock-in thermography},
 pages = {6306--6312},
 volume = {96},
 number = {11},
 journal = {J. Appl. Phys.},
 doi = {10.1063/1.1811390}
}

@article{Xu.2023,
 author = {Xu, Kai and Guo, Jiali and Raciti, Grazia and Goni, Alejandro R. and Alonso, M. Isabel and Borris{\'e}, Xavier and Zardo, Ilaria and Campoy-Quiles, Mariano and Reparaz, Juan Sebasti{\'a}n},
 year = {2023},
 title = {In-plane thermal diffusivity determination using beam-offset frequency-domain thermoreflectance with a one-dimensional optical heat source},
 pages = {124376},
 volume = {214},
 journal = {Int. J. Heat Mass Transf.},
 doi = {10.1016/j.ijheatmasstransfer.2023.124376}
}

@article{Yang.2013,
 author = {Yang, Jia and Maragliano, Carlo and Schmidt, Aaron J.},
 year = {2013},
 title = {Thermal property microscopy with frequency domain thermoreflectance},
 volume = {84},
 number = {10},
 journal = {Rev. Sci. Instrum.},
 doi = {10.1063/1.4824143}
}



\end{document}